\documentclass[manuscript,nonacm]{acmart}

\setcopyright{none}

\AtBeginDocument{%
  }

\usepackage{comment}
\usepackage{booktabs}
\usepackage{longtable}
\usepackage{subcaption}
\usepackage{geometry}
\usepackage{censor}
\usepackage{xltabular}

\newcommand{\comm}[1]{{\color{blue}\textsf{[[!!: #1]]}}}
\newcommand{\commDM}[1]{{\color{red}\textsf{[[!!: DM: #1]]}}}
\begin{document}

\title{Examining Facility-Level Biases and Harms Through Misconduct Data – An Input to Carceral Algorithms}

\author{Aleena Sultan}
\email{ags019@bucknell.edu}
\correspondingauthor
\authornotemark[1]
\affiliation{%
  \institution{Bucknell University}
  \city{Lewisburg}
  \state{Pennsylvania}
  \country{USA}
}
\author{Logan Hill}
\correspondingauthor
\affiliation{%
  \institution{Bucknell University}
  \city{Lewisburg}
  \state{Pennsylvania}
  \country{USA}}
\email{lwmh001@bucknell.edu}

\author{Dasha Pruss}
\correspondingauthor
\affiliation{%
  \institution{George Mason University}
  \city{Fairfax}
  \state{Virgina}
  \country{USA}}
\email{dpruss@gmu.edu}

\author{Nathan C. Ryan}
\correspondingauthor
\affiliation{%
  \institution{Bucknell University}
  \city{Lewisburg}
  \state{Pennsylvania}
  \country{USA}
  }
\email{nathan.ryan@bucknell.edu}

\author{Darakhshan J. Mir}
\correspondingauthor
\affiliation{%
  \institution{Bucknell University}
  \city{Lewisburg}
  \state{Pennsylvania}
  \country{USA}}
\email{d.mir@bucknell.edu }

\author{Vanessa A. Massaro}
\affiliation{%
  \institution{Bucknell University}
  \city{Lewisburg}
  \state{Pennsylvania}
  \country{USA}}
\email{v.a.massaro@bucknell.edu}

\author{Holiness Kerandi}
\affiliation{%
  \institution{Bucknell University}
  \city{Lewisburg}
  \state{Pennsylvania}
  \country{USA}
  }
  \email{htk002@bucknell.edu}

\author{Sushma Upadhayay}
\affiliation{%
  \institution{Bucknell University}
  \city{Lewisburg}
  \state{Pennsylvania}
  \country{USA}
  }
  \email{su004@bucknell.edu}

\author{Lace Ronald}
\affiliation{%
  \institution{Independent Researcher}
  \city{Medford}
  \state{Massachusetts}
  \country{USA}}
\email{lace.m.ronald@gmail.com}

\author{Tara Lewis}
\affiliation{%
  \institution{University of Illinois, Chicago}
  \city{Chicago}
  \state{Illinois}
  \country{USA}}
\email{theosl2@uic.edu}

\author{Jenna Christian}
\affiliation{%
  \institution{Bucknell University}
  \city{Lewisburg}
  \state{Pennsylvania}
  \country{USA}}
\email{jmc083@bucknell.edu}

\renewcommand{\shortauthors}{Sultan et al.}

\begin{abstract}
Classification algorithms are ubiquitous components of prison infrastructure in the modern carceral state; they rely on risk assessment tools to sort incarcerated individuals into prison security levels, assign rehabilitative programs, and determine an individual’s eligibility for parole. Thus, it is paramount that these tools have high predictive fidelity and counter known sources of bias. One such algorithm that has been used across the US is STRONG-R. We draw attention to implicit assumptions of objectivity that influence the development and application of these algorithms and how they impact the lives of people while incarcerated, an understudied aspect in prior Fairness, Accountability, and Transparency literature on risk assessment tools.  The application of predictive algorithms across the carceral system rests on the assumptions that their input variables all carry stable, comparable meaning across its prisons and that the data collected from within those prisons is objective and unbiased. However, one input variable for STRONG-R-the number of reported misconducts of an incarcerated individual–places an unsubstantiated amount of weight on the variable culture and design of different prisons and the day-to-day decisions of their staff. Every carceral system stipulates detailed rules and policies on how incarcerated people can conduct themselves and what constitutes violations of these rules, termed as ``misconduct'' or more colloquially as a ``write-up.'' Misconduct charges are associated with various kinds of harm such as placement in solitary confinement, an increase in prison security level, removal from rehabilitative programming, and a possible reduced likelihood of parole.  Using data from Pennsylvania, we establish baseline misconduct rates for prisons statewide. Moreover, we use member checks with members of our team with lived experience of incarceration to classify misconducts into categories that reflect day-to-day decisions by prison staff, including which misconduct charges are more or less at their discretion. Finally, the prison system in Pennsylvania claims to address racial biases in its algorithmic decision-making, but we find that rates of misconducts are still racialized. Specifically, after normalizing these rates by population, Black people on average have a 1.42 times higher rate of being charged with misconducts, 1.44 times higher rate of being charged with more discretionary misconducts and 1.5 times higher rate of being placed in solitary confinement as a result of a misconduct charge. We conclude by critically discussing implications of our work for the design and use of carceral algorithms.

\end{abstract}



\received{\today}

\maketitle

\StopCensoring
\section{Introduction} 
In the U.S. criminal legal system, risk assessment and classification algorithms have become a core part of the “data-driven” policymaking infrastructure of the carceral state \cite{schrantz_how_2018}. While recidivism risk assessment algorithms that seek to assess the risk of an individual returning to prison after release have been the focus of much scholarship in the Fairness, Accountability, and Transparency of Computing Systems literature \cite{meyer_flipping_2022,barabas_studying_2020,green_false_2020,green_disparate_2019,pruss_ghosting_2023,zilka,riley_overriding_2024,lum_impact_2020,savage_how_2026,eiger_technology_2026}, little attention has been paid to carceral algorithms that shape the lives of people \textit{while incarcerated}. 
This includes algorithms used to determine incarcerated individuals' prison security level, assess their likelihood of being victims or perpetrators of sexual assault, and determine their suitability for parole \cite{massaro_carceral_2022,dhar2025uncertainty}. The Static Risk Offender Needs Guide -- Revised (STRONG-R) algorithm, for instance, is used in many states to (among other things) classify incarcerated individuals into custody levels that reflect how restricted or ``secure'' the housing is, 
ranging from least to most restrictive, with higher custody levels being housed in environments with stricter surveillance, less access to the outside world, and fewer privileges \cite{PADOCreception}. Prison classification decisions can profoundly shape incarcerated individuals' lives into the far future, affecting proximity to family, opportunities for employment and education, and the possibility of parole.

STRONG-R uses input data collected from incarcerated individuals, both from the basic data infrastructure of the criminal legal system as well as in the form of tests that examine and subsequently score family, background, socioeconomic status, personality, education, drug use, criminal history, and a host of other ``criminogenic factors'' ~\cite{andrews1989recidivism}. Among the many input variables to STRONG-R are some important ``dynamic'' variables, such as a person's recent record of rule violations (`misconducts'), program completion (such as ``Violence Prevention''), and job performance, which are used to reassess risk dynamically in response to individual behavior~\cite{hamilton_designed_2016}. These variables are 
correlated with so-called ``recidivistic outcomes,'' an umbrella term that includes future violations of rules while incarcerated as well as outside the prison after release~\cite{singh_static_2018}.  The latter has been the focus of most work in the FAccT literature.

Crucially, classification systems are assumed to apply uniformly to carceral facilities, or State Correctional Institutions (SCIs), across the agency that adopts them, as evidenced by the practice of customizing the weights of parameters in tools like STRONG-R to the particular demographics of the Pennsylvania Department of Corrections (PADOC) 
\cite{hamilton_designed_2016}. We find, however, that the type, frequency, and outcome of misconduct charges -- important dynamic input variables for STRONG-R -- are dependent on a host of factors that characterize the prison facility and its culture, rather than the risk profiles of incarcerated individuals. Turning to our case study of Pennsylvania, STRONG-R’s classification decisions across the PADOC are not uniform -- they are intimately tied to the conditions at particular prisons. For instance, a misconduct charge at SCI Chester -- a security level 3 men's prison close to Philadelphia -- is considered by STRONG-R as equivalent to a misconduct charge in SCI Pinegrove, a security level 4 men's prison that also houses young adults. The validity of STRONG-R’s output, and the legitimacy of the parole and housing decisions built on top of it, depend on this equivalence. We argue that this claimed equivalence does not hold.

By centering attention on misconducts, a factor that can only be measured from within the prison environment, we invert the notion that incarcerated individuals are solely responsible for introducing risk to prison environments. We draw inspiration here from past work that `flips the script' on criminal risk assessment by instead assessing the harms the carceral system poses to people \cite{meyer_flipping_2022, barabas_studying_2020, massaro_carceral_2022}. To examine a tangible dimension of this harm, we evaluate the distribution of corresponding punishments for misconduct charges in the form of solitary confinement, a significant source of harm experienced by incarcerated people as indicated by the lived experiences of formerly incarcerated people \cite{massaro-geo}. While we do not focus on the harm of a negative parole decision in this article, it has been shown that the severity and frequency of misconducts are also important input variables in the predictive systems behind those decisions \cite{treaster_parole_2022,wang}.

We illuminate how disparate treatment manifests using a three-step approach.  First, we trace the stages of the misconduct process in a flowchart triangulated on PADOC policy documents (see Figure~\ref{fig:flowchart}) \cite{massaro-geo, padoc-adm801}.  Our understanding of the misconduct process, and especially the ways that it is vulnerable to discrimination, is shaped by the substantial contributions of several justice-impacted experts in the \censor{Prison} Data Collective.  Second, using data provided to us by the PADOC, we examine misconduct records for each individual operating prison within the PADOC 
between February 2024 and December 2024, using the recently updated policy on Inmate Discipline -- the document that defines, categorizes and enforces misconduct write ups -- to identify trends in the frequency, type, and outcome of misconduct charges with respect to the individuals who were charged and their representation of the population of the SCI. Such a framing allows us to consider the factors introduced by the prison environment, particularly those concerning the practical applications of policy at the discretion of prison staff.  Finally, we seek to quantify the relative rate of a facility issuing a misconduct charge, event and demographic count per month of who is receiving a misconduct charge, again using data provided to us from the PADOC. For each SCI, and within each race and sex group, we estimate these relative rates throughout the misconduct process: the frequency and class of charges, use of pre-hearing solitary confinement, and use of disciplinary solitary confinement. We then highlight the disparity between relative rates of harms and the racial make-up of the SCI within which they took place.

We start by providing background on the risk classification and misconduct process in the PADOC, as well as connections to existing scholarship on bias in carceral algorithms. We then describe our PADOC dataset, our quantitative and participatory qualitative research methods, and the metrics we used to analyze our data (events, charges, and people). We then highlight our key findings on prison variability and racial disparities in reported misconducts. We find that institutions' punitive environments, in as far as they are revealed through reported misconducts, are highly non-uniform: even within prisons of the same security level, the rates of incidence of misconducts vary, arbitrarily so. We also find that prisons across the PADOC (with the exception of one) disproportionately punish Black people, who consistently experience higher rates of misconduct rates as well as harms from those misconducts such as solitary confinement.  

Collectively, the highly variable misconduct rates and variable (yet high across the board) racially disparate responses to misconducts reveal previously invisible peaks and valleys in the supposedly smooth landscape of cultures and informal practices at carceral facilities within a security level throughout the PADOC. We argue that this fundamentally compromises the purported objectivity of classification decisions made by STRONG-R and is likely to contribute to feedback loops in such decisions, wherein the classification decision itself alters the future variables that feed into it. More broadly, our findings cast doubt on the validity of such tools and underscore the need for critical scrutiny from justice-impacted perspectives into these systems' design and on-the-ground implementation, extending and generalizing past scholarship on algorithmic bias in recidivism risk assessment instruments outside the prison context. 


\section{Background and Related Work}

\subsection{Risk Classification in the PADOC}


In 2023, the PADOC replaced its existing classification algorithm -- the Pennsylvania Additive Classification Tool (PACT) -- with STRONG-R, a fully integrated risk assessment, needs assessment, and classification algorithm, with applications ``for pretrial defendants, incarcerated people, and people charged with offenses supervised in the community'' \cite{hamilton2018static, ahlin_racial_2023, padoc_fy2024-25}. Based on the performance of a sample of incarcerated individuals, a correlation is established between variables (including data from the routine record-keeping of the carceral system as well scores on tests administered to incarcerated people asking questions about residential status, education, employment, relationships, drug use, personality, and so on) and a recidivistic outcome \cite{hamilton_designed_2016}. This sample, according to this logic, helps establish the link between crimongenic factors and the outcome of an individual ``relapsing'' to ``criminal behavior''~\cite{prins:critical-meta-review-risk-assessment}. From the outcome data for a sample, a risk classification system interprets future test scores as predictive of the same behaviors \cite{Wormith}.  Once a person is incarcerated, STRONG-R is used periodically in `reclassification' processes that inform decisions to transfer individuals between custody levels (sometimes leading to transfer between prison facilities). 



Tools like STRONG-R are fundamental to the process of classifying individuals within the criminal legal system and their use is widespread across the US \cite{werth}. In the eyes of prison administrators, actuarial tests and classification algorithms for “custody needs” are convenient, economical, and objective \cite{alexander_handbook_1992}. 
Internal documents describe actuarial risk assessments as ``more consistent'' but ``less flexible'' than the judgment of clinicians and ultimately advocate for a ``structured clinical approach'' that utilizes such tools under clinical supervision.~\cite{bucklen_research_2001} However, the implementation of actuarial assessments as “evidence collection tools” for a clinician to interpret and apply has been presented in corrections policy not as the end goal but as a transitory practice while the “predictive validity” of assessments is refined \cite{falzer_valuing_2013}.  This approach falls in line with the psychological consensus of ``the superiority of actuarial assessment over unstructured clinical judgment,''~\cite{oleson_training_2011}  with some scholars going so far as to advocate for immediate adoption of an actuarial-only approach; clinicians would only compromise the predictive validity of the assessment they are interpreting \cite{oleson_training_2011,yang_, grove_comparative_1996,quinsey_violent_1998, monahan_classification_2006}.


Some evaluative literature of risk assessments has identified points of failure, and it is worth highlighting one such example, both for its similarities to our own findings in a different stage of algorithmic classification and for its lack of acknowledgment by the architects of future assessments. The first inter-rater reliability test of the Levels of Service Inventory Revised (LSI-R), the primary risk-and-needs test in the PADOC at the time and the basis for STRONG-R’s assessments, found that the prison staff charged with administering the exam disagreed with alarming frequency on the interpretation of the answer to nearly every question, most of which had binary “yes-no” responses. Agreement scores were somewhat improved by retraining staff, but still remained disappointing \cite{austin_reliability_2003}. The critical finding was that administrative reliability degraded with time between trainings, but this went unacknowledged as algorithmic classification systems entered their fourth generation. STRONG-R’s own Risk and Needs assessments sought to remedy the LSI-R’s lack of “objectivity” and its “use of less-than-optimal predictive items” \cite{hamilton_designed_2016}. Still, the literature that tested STRONG-R’s efficacy, even during its deployment in the Washington Department of Corrections, failed to address the known flaws of its predecessors; an inter-rater reliability test was conducted early in development, but it used four video-recorded interviews with 33 staff members, immediately following a 2-day training \cite{hamilton_designed_2016}. To our knowledge, no inter-rater reliability test of facility personnel in the specific environment of the PADOC has ever publicly reported for STRONG-R.  

An important input variable to STRONG-R that is ripe for precisely this sort of discretion is the number of misconducts that an incarcerated person is charged with within a given time period. For context, we detail the process by which incarcerated individuals are charged with and punished for misconducts.

\subsection{The PADOC Misconduct Process}

The Pennsylvania Department of Corrections (PADOC) operates 23 SCIs (see Table~\ref{tbl:results_summary}). Of these, 21 are designated as ``men's'' prisons and two as ``women’s'' prisons \cite{padoc-staffing}.\footnote{Both ``female-designated'' and ``male-designated'' prisons, as the PADOC often describes these institutions, house transgender people, yet no information in the data we were given codes gender or sex beyond the binary. In the rest of the paper we drop quotes and use male-designated or female designated (or men's or women's prisons) to indicate PADOC's own categorization of their prisons.} SCIs are grouped into four distinct security levels, ranging from 1 to 4, with 4 having the most restrictive conditions and fewer privileges \cite{PADOCreception}. As an illustration of the breadth of these conditions, consider SCI Chester, a security level 3 facility where a ``Little Scandinavia'' unit was established May 2022 that grants incarcerated individuals unique privileges including ``single cells, a full commercial kitchen, a grocery program, a designated green space, and an interior design meant to encourage interaction and collaboration'' \cite{noauthor_scandinavian_nodate}.


Across SCIs of all security levels, the PADOC has a single policy for sanctioning \textit{misconducts}, that is, any behavior of an incarcerated individual that is an ``alleged violation of Department rules, regulations, or policies” ~\cite{padoc-adm801}.\footnote{The PADOC does not distinguish between a misconduct that was attempted and one that was successful. For example, a misconduct for ``presence in an unauthorized area'' could mean that an individual was physically present in an unauthorized area, or an action was interpreted as an attempt to enter an unauthorized area, such as walking in the direction of the area in question.} Misconducts are made up of charges, split between Classes A, B, and C. In some cases, multiple charges from the three different classes can be `stacked' under a single misconduct event, similar to the stacking of charges in regular criminal court proceedings \cite{crespo_hidden_2018,nam2025bad}.\footnote{A parallel between the misconduct process in prisons and the criminal court system is the tendency to do harm without due process. Charge stacking in prisons mirrors the issue of charge stacking by prosecutors, where defendants are intimidated into relinquishing their right to a fair trial or, in this case, a fair hearing \cite{nam2025bad}. The data collected from the PADOC only contains instances of misconducts that went to a formal hearing, as all records of informal resolutions are regularly destroyed. Explicitly, the defendant’s account of events is not to be recorded. Formal hearings for multiple charges are not uncommon, leaving no reason to believe that the same is not the case for informally resolved misconducts. Informal resolutions, subject only to the discretion of the Shift Commander, include: cell restrictions, revoked access to phone, yard, or kiosk, loss of commissary, forced and unpaid labor, loss of job, and restitutions for damaged property \cite[Section 2]{padoc-adm801}.} Class A charges are considered the most serious and are primarily violent, but also include “possession of controlled substances” and “engaging in sexual acts with others or sodomy.” Class A charges are uniquely ineligible for the “informal resolution” process, requiring every reported violation to receive a formal investigation and hearing from a Hearing Examiner. Class B charges are typically non-violent, including “refusing to obey an order,” “possession or circulation of a petition,” and “destroying, altering, tampering with, or damaging property.” Class C charges are the least severe, including behavior such as “smoking where prohibited or possession of any tobacco products”~\cite{padoc-adm801}.

 Unlike Class A, Class B and C charges are eligible for an informal resolution at the discretion of the Shift Commander. Notably, completion of informal resolutions are not recorded in risk classification tools. Formally resolved misconducts, however, are. We note that the data provided to us by the PADOC only records formally resolved misconducts~\cite{padoc-adm801}. We explore this relationship in Section~\ref{sec:results}.

\begin{figure}
\includegraphics[width=.9\textwidth]{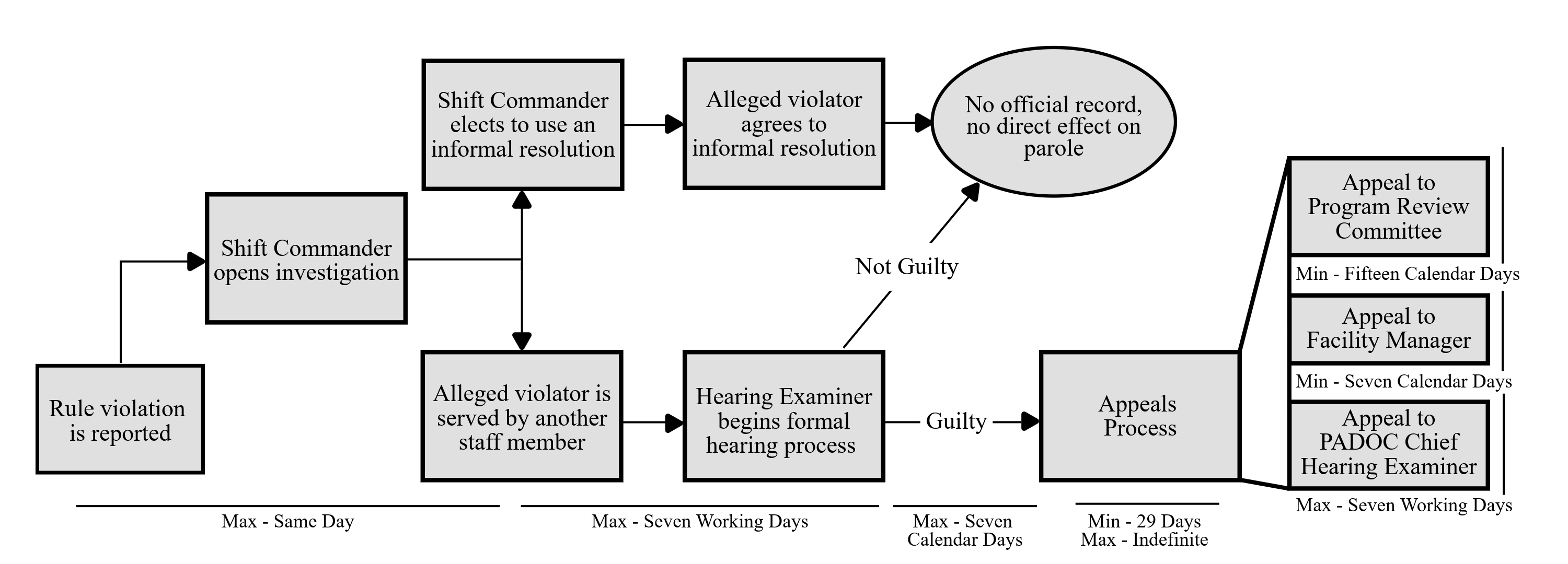}
    \caption{A flowchart describing how a reported rule violation can get resolved and, if it results in a guilty verdict, the possible kinds of appeal.  The text below the boxes indicates how long each step of the process might take.}\label{fig:flowchart}
    \Description{The image is a collection of rectangles connected by arrows.  The rectangles correspond to steps in how a reported rule violation can get resolved (Guilty or Not guilty) and if a Guilty verdict is found, the image describes three different appeal opportunities.  In the same day a rule violation is made, the shift commander opens an investigation and decides whether to use an informal resolution or to have another staff member serve the alleged violator.  If an informal resolution is elected, the alleged violator agrees to the informal resolution and the reported rule violation will have no effect on their parole.  These two steps should take more than 7 working days.  If, on the other hand, the alleged violator is being served, the formal hearing process must begin within 7 working days.  If the alleged violator is found not guilty, the reported rule violation will have no effect on their parole.  If they are found guilty, they can initiate an appeals process which will take at least 29 days (there is no upper limit for how long this step can take) and the appeal will be heard by the Program Review Committee, the Facility Manager and the PADOC Chief Hearing Examiner.}
\end{figure}

To see how incarcerated people go from being charged with misconducts to experiencing harmful repercussions, it is helpful to understand the process by which rule violations make their way through the PADOC (summarized in Figure~\ref{fig:flowchart}). First, SCI staff members submit written reports of misconducts to the Shift Commander,  
who then initiates the first steps of investigation; the incarcerated individual charged with the misconduct must be served the relevant paperwork on the same day, otherwise the Shift Commander must justify the delay in the report to the Hearing Examiner. The defendant is required to submit their statement and requests for witness statements by the following morning, and a hearing is supposed to be scheduled no less than 24 hours and no more than 7 working days after the person is served with the write up. 
After the hearing, depending on whether the incarcerated individual was found guilty, they may appeal their punishment within 15 calendar days to the program review committee. The final stage of appeals for incarcerated individuals, following at least 30 days of solitary confinement, 
is the Chief Hearing Examiner, tasked with reading appeals from across the entire PADOC and reaching a decision within seven days. 

Regardless of the outcome of this resolution process, incarcerated people who are charged with misconducts often face solitary confinement within restricted housing units (RHUs), both while they are awaiting a formal hearing (referred to as `pre-hearing confinement'\footnote{Although there is no stated cap on the amount of time an incarcerated individual can be kept in pre-hearing confinement, based on the policy dictating that for any given misconduct -- other than drug-related misconducts -- we can reasonably expect that a hearing must take place within 7 working days of the violation having occurred. In practice, however, this standard is frequently not met: we found instances of pre-hearing confinement lasting as long as 3 years.
}) and after an individual has been found guilty (referred to as `disciplinary custody'). Solitary confinement involves intense isolation that differs substantially from the experience of incarceration in the general prison population. Although conditions of solitary confinement vary across prisons and jurisdictions, three characteristics have come to define its practice in the United States: 22- or 23-hour confinement in a cell each day, severe restrictions on prison activities such as visits or programming, and widespread use of long-term isolation \cite{pullen-blasnik_population_2021}.  
RHUs serve two custody needs: administrative and disciplinary. Pre-hearing confinement in an RHU is classified as administrative custody; maximal sanctions for Class A or B misconducts place incarcerated individuals into RHUs under disciplinary custody. For the incarcerated individual, time spent in pre-hearing confinement and time spent in disciplinary custody following a sanction is the same experience. Both uses of RHUs are relevant to our findings, but the focus of this paper is the disparate use of disciplinary custody. \cite{pullen-blasnik_population_2021}. 

There are racial disparities both in who is charged with misconducts and how those misconducts are punished. In 2016, the \emph{New York Times} published a comprehensive report on racially biased treatment within the New York State Department of Corrections and Community Supervision in the form of infraction tickets. In 2022, the Inspector General confirmed that “a Black incarcerated individual was nearly 22 percent more likely to be issued a Misbehavior Report than a White incarcerated individual.” \cite{lang_racial_2022} Simultaneously, examinations into the population prevalence of disciplinary treatment within Pennsylvania prisons revealed that Black Pennsylvanians were 8.2 times more likely than white Pennsylvanians to be placed in solitary confinement \cite{pullen-blasnik_population_2021}. In light of the trend of racial disparities manifesting through the prison system’s disciplinary procedures, further investigation of racial bias in the misconduct process of the PADOC is warranted.

\subsection{Bias in Carceral Algorithms}


Countless scholarship has demonstrated that racism is baked into the carceral system's fundamental structure \cite{hinton_unjust_2018, alexander_new_2012, gilmore_golden_2007}, and recidivism risk assessment tools have been widely critiqued in the FAccT and related literature as playing a role in entrenching or exacerbating this structural injustice \cite{meyer_flipping_2022,barabas_studying_2020, chouldechova2017fair, dressel2018accuracy, green_false_2020, zilka, lum_impact_2020, green_disparate_2019,pruss_ghosting_2023, riley_overriding_2024}. Perhaps most infamously, a 2016 audit of the COMPAS risk assessment algorithm by journalists at ProPublica revealed that it was ``likely to falsely flag black defendants as future criminals, wrongly labeling them this way at almost twice the rate as white defendants'' \cite{angwin_machine_2016}. Since then, many researchers have examined sources of algorithmic bias in these systems, including the choice of problem formulation, variable selection, data sampling, and determination of risk thresholds \cite{green_false_2020, zilka, lum_impact_2020}, as well as discretionary use by human decision-makers \cite{green_disparate_2019,pruss_ghosting_2023, riley_overriding_2024}. For instance, it is common for risk assessment tools to use ‘arrest’ as a proxy for recidivism because ``the models predicting rearrest require a shorter prediction timeframe than those requiring further justice system involvement'' \cite{hamilton_designed_2016}; however, this operationalization has been found to exacerbate racial bias due to disparities in policing practices \cite{zilka}.

Even when algorithms are built in a way that explicitly quarantines any `contaminated' data, biased feedback loops can still result. The users of predictive policing algorithms can inject bias when “existing cracks between deployment and development” do not address the needs of all stakeholders, despite appropriate modeling choices \cite{chapman2022data}.  This phenomenon is especially relevant to carceral algorithms that predict broad `recidivistic behavior' while incarcerated, on parole, or following release. 
Moreover, even if these algorithms could be made more fair, critics have pointed out deeper normative and epistemological problems with basing decisions on value-laden conceptions of criminal risk \cite{barabas_studying_2020, green_false_2020, pruss2021mechanical, massaro_carceral_2022}. 


In the case of STRONG-R, at a theoretical level is algorithm is likely to disproporionately punish Black incarcerated people because of its choice of input and output variables. Specifically, Workman \cite{workman_ai_2025} argues that age at first conviction, highest level of education, average monthly income, primary residence, and participation in vocational programming -- all input variables for STRONG-R -- are likely to be proxies for race due to patterns of historical oppression. 
\cite{massaro_carceral_2022} likewise found that PACT, the predecessor to STRONG-R, was replete with racial bias and inaccuracies. Our paper provides the first empirical evidence of how such bias manifests in STRONG-R and what impacts it has on the lives of incarcerated individuals.

\section{Methods}\label{sec:methods}

This paper treats the prison facility as the primary unit of analysis. Individuals' trajectories are influenced by their recorded misconducts which, in large part, are a consequence of exposure to the prevailing environment in a given facility \cite{massaro-geo, nam2025bad}. To analyze the prisons themselves, we rely on de-identified data we received from the PADOC as part of a research proposal, as well as data publicly released by the PADOC.

\subsection{Dataset Description}\label{sec:data-description}

We use a dataset we acquired from the PADOC using the Corrections Research Approach Request.\footnote{\url{https://www.pa.gov/services/cor/submit-a-research-proposal}} In 2018, we requested data on all variables that influence parole outcomes for incarcerated people who were in the system in 1997, 2002, 2007, 2012, and 2017. The requested set contains deidentified data on 146,793 people. In 2025, we submitted and updated  a request for, and received, data containing the same variables as our first request but for the years 2019-2024. This set contains 84,181 unique people. Since the number of misconducts is an important dynamic factor that is assessed each time there is a possibility of a person going up for parole, including through the application of STRONG-R, the provided data has detailed information on the misconducts associated with each de-identified individual. As we note in the Introduction, the frequency and type of misconducts are used as input variables for STRONG-R to predict ``recidvistic behavior'' both inside and outside the prison.
 
The PADOC data we were provided has information on the misconduct associated with each de-identified individual; the SCI where the misconduct was recorded, charged, and sanctioned; where and when the misconduct was recorded; and the recorded race and demographic information of the person. However, as we describe in detail in Section~\ref{sec:results}, many of our metrics are rates that rely on the population of incarcerated people present in an SCI at a given time. While we do have information on the race of a person charged with a misconduct (along with the date and location), we do not have information to calculate the racial makeup of a population incarcerated in a particular SCI during a specific time period. Therefore, we use publicly available data from the PADOC’s Monthly Population Profile Reports.\footnote{\href{https://www.pa.gov/agencies/cor/about-us/research-and-statistics/monthly-population-reports}{https://www.pa.gov/agencies/cor/about-us/research-and-statistics/monthly-population-reports}} Prior to 2026, the PADOC only published data on the racial makeup of the population of an SCI in the last monthly population profile report of the year~\cite{padoc_monthly_dec_2024}. Section \ref{sec:pop-estimate} describes how we estimate this racial makeup for each month of 2024.

As PADOC policy around misconducts can change, to offer a consistent picture of the in-prison environment, all the metrics we calculate use data from 2024. In January 2024, the PADOC recategorized misconduct charges such that some of the misconduct charges listed under Cateogory A (those that require a formal resolution) under the prior policy~\cite{pennsylvania-old-adm801} were moved to Class B in the new policy~\cite{padoc-adm801}. For example, Attachment 1-A of the prior policy~\cite{pennsylvania-old-adm801} lists ``Tattooing'' and ``Indecent Exposure'' as a Category A charge that is ineligible for informal resolution, whereas Attachment 1-A of the current policy (effective February 2024)~\cite{padoc-adm801} lists it as a Category B charge that is eligible for informal resolution. Thus, all the metrics we compute in Section~\ref{sec:sci-comp} are based on the time period from February 2024 to December 2024 when the new policy went into effect. Additionally, we note that the changing policy is a recognition from even the PADOC of the discretionary nature of these charges.

In the next section, we discuss a key component of our methodology, that of studying the impacts of the carceral system by constructing research collectives that situate justice-impacted people as researchers rather than only as subjects.

\subsection{\censor{Prison} Data Collective Methodology}

The \censor{Prison} Data Collective is a coalition of academic researchers and justice-impacted community members that was formed in 2025. Our structure draws on principles of feminist research praxis \cite{hesse,sangtine,johnston,massaro2019} that have long sought to destabilize the power structures of the Academe and advance plural and experiential knowledge. At the same time, these principles have not brought people with experiential knowledge into the research and writing process \cite{blank}.  This lacuna further contributes to a lack of understanding of the lived experiences of confinement \cite{bloch}. We see the collective as one effort, aligned with the work of the Indiana Women’s History Project \cite{the2023would} to answer both the need to bring plural knowledges into the writing process~\cite{blank} and the need to attend to the in-prison experience \cite{jackson2025prison}. Our group is a unique addition to this work in that we use both qualitative and quantitative methods to guide our examination of the prison system. 

Our approach to studying the prison system draws on combining qualitative methods, mainly autoethnographic methods of self-study \cite{crawley,jackson2025prison} with constructing ``counterdata'' or ``counteranalyses'' that counter the ideologies and assumptions underlying quantitative analyses of the carceral state \cite{burrell2024keywords, d2022official, padoc_historical_stats}. As per our data agreement with the PADOC, we are limited in who can access that data in its raw form. For practical purposes, we are further limited by the technical expertise of members of our group. We address the barriers to full integration in academe, challenges and barriers elsewhere. In this paper, which is almost exclusively based on quantitative analysis, we determined variables and categorizations for our analysis in a \censor{Prison} Data Collective workshop session, ``Making Sense of Misconducts'' on July 15, 2026 with justice-impacted members of our collective. In this specific paper, the input from that subset of our collective informed our variable selections for further quantitative investigation.  We were able to postulate that the prison facility itself has influence on both the frequency of misconduct charges and the ways the misconducts are resolved. Thus in our analysis, we sought to attend to metrics that help us use prisons as variables of analyses. The next section details these metrics. 

\subsection{Our Metrics: Measuring Prison Variability and Racial Disparity}

To get a more complete picture of misconducts at the facility level, we distinguish three ways in which misconducts could reasonably be counted, revealing three different dimensions of misconducts.
\begin{enumerate}
\item \textit{Events.}  Each misconduct is a distinct ``event'' that results in one or more charges specified in the PADOC disciplinary policy~\cite{padoc-adm801}. Justice-impacted members of our collective have drawn attention to the distinction between an ``event'' and the ``stacking'' of charges on top of that distinct event. This phenomenon has also been observed and reported by non-profits such as The Prison Policy Institute~\cite{nam2025bad}. Here we focus on the prevalence of each event (reported in the PADOC data as a unique misconduct number) in the incarcerated population at a prison over a specific time period.

\item \textit{Charges.}  When considering ``charges'' we are seeking to understand the prevalence of misconduct charges in the incarcerated population in a given prison in a specific time period. As noted above, one event may be associated with multiple charges, potentially resulting in multiple sanctions.

\item \textit{People.} This aspect focuses on the number of unique people incarcerated in a facility who have been charged with a misconduct over a specific time period.
\end{enumerate}

For each of these ways of counting misconducts, we seek to understand their variability across the 23 different SCIs within the PADOC, as well as the racial disparities across those prisons, using two metrics. One, to characterize prison variability, we calculate Risk Rates (specified in Section~\ref{sec:sci-comp}) that rate how ``risky'' an SCI is compared to SCIs of the same security level when considering the prevalence of each of these measures of misconducts noted above. Second, to measure the racial disparities in reported misconducts, we calculate the per capita misconduct rates for each SCI for Black and white people and then report the relative rates as defined in~\ref{eqn:race-comp}. We note that we only focus on the disparity between people coded as ``Black'' or ``White'' in the PADOC data, as they together make up 86\% of the total incarcerated population for 2024.\footnote{We note that people coded as ``Hispanic'' make up 13\% of PA's incarcerated population. We also note that there are widespread concerns about the lack of accuracy on ethnicity in carceral data and that this disproportionately impacts the accurate measurements of people coded as ``Hispanic.''}

Furthermore, to understand how prison variability and racial disparities are expressed in different kinds of misconducts, we examine how these metrics change with the nature of misconducts. We classify misconducts in two ways. One, we use the PADOC’s categorization of “violent” and “non-violent'' misconducts. Two, based on the lived experiences of justice-impacted members of our collective,  we categorize the list of misconduct charges into those that that were more or less up to the discretion of the prison staff (``more discretionary'' and ``less discretionary'') and those that we did not clearly code as one or the other, charges we code as ``neither'' (discretionary nor non-discretionary). See Appendix~\ref{tab:charges} for details of our categorization.

Finally,  to understand how facility variability and racial disparities are expressed in one specific but salient harm that incarcerated people face as the result of a sanction from a misconduct or the process of in-prison adjudication of the misconduct, we consider the rates of being placed in isolation from the general prison population for disciplinary sanctions (what we refer to as solitary confinement) or being placed in isolation before the misconduct hearing occurs (pre-hearing confinement.) 

\subsubsection{Population Distribution Estimates}\label{sec:pop-estimate}

As mentioned in Section~\ref{sec:data-description}, the racial makeup of the incarcerated population for each SCI was not included in the data released to us from the PADOC, which is essential in determining the racial disparity of misconducts in general.  To remedy this, we relied on the publicly available Monthly Population Reports from March 2024~\cite{padoc_monthly_mar_2024} and December 2024 \cite{padoc_monthly_dec_2024}, the only two in that year that contained information about the racial demographics of the SCIs. The number of Black and white incarcerated people at each SCI in those two months were essentially the same and the total population at each SCI did not change very much from year to year, and so we found the average population of each SCI over the 11 months and used the average of the March 2024 and December 2024 Black and white population data to find the rates we report below.

\subsubsection{Prison Variability: Risk Rates}\label{sec:sci-comp}
Using the data from February 31, 2024 to December 31, 2024, we analyzed the rates of misconducts per SCI in proportion to the total population of that facility. The Risk Rate ($RR$) is useful for comparing different SCIs in regard to how often someone incarcerated in that facility could expect to receive a misconduct. Because SCIs with different security levels might be expected to have different approaches to misconducts, we compare misconducts within security level.  Let $M_i$ be the combined number of misconducts in all SCIs of Security Level $i$ and let $P_i$ be the combined population of all SCIs of Security Level $i$.  For each SCI $S$ of Security Level $i$, we calculate the number $M_{S}$ of misconducts in that SCI and the total population $P_S$ of that SCI.  Then, we calculate the misconduct rate of each SCI $S$ in Security Level $i$ relative to the baseline rate in Security Level $i$:
\begin{equation}\label{eqn:sci-comp}
RR_{S,i} = \frac{M_S/P_S}{M_i/P_i}
\end{equation}

\noindent We do this for each of the 11 months of 2024 (starting February) and then report the mean of those quantities. To capture how often someone in a prison could expect to receive a misconduct that is violent, non-violent, discretionary, and non-discretionary, we similarly calculate the ratio $RR_{S,i}$ as in \eqref{eqn:sci-comp}, but only considering those misconducts are that belong to the class being considered.  For example, we use $RR_{S,i}^\text{vio}$ (resp., $RR_{S,i}^\text{non-vio}$) for the relative rate of violent (respectively for non-violent) misconducts in SCI $S$ in comparison to all violent (respectively for non-violent) misconducts in all SCIs of Security Level $i$. By $RR_{S,i}^\text{more disc}$, $RR_{S,i}^\text{less disc}$, and $RR_{S,i}^\text{neither}$ we mean, respectively, the analogous relative rates for, respectively, more discretionary, less discretionary and neither more nor less discretionary misconducts. 

Finally, to assess how often someone in a prison could expect to experience pre-hearing confinement, denoted by $RR_{S,i}^\text{pre-hearing}$, we measure the relative rates of those misconducts that resulted in pre-hearing confinement and by $RR_{S,i}^\text{solitary}$ we mean the relative rates of those misconducts that resulted in solitary confinement.  If SCI $S$ has one of these rates bigger than $1.00$, that means that SCI $S$ makes more misconduct charges of that particular type more often than the other SCIs in the same Security Level.  When it is clear from context, we drop the superscripts.


\subsubsection{Racial Disparity: Relative Per Capita Rates by Race}\label{sec:race-comp}

With estimates of the racial makeup of each SCI, found as described in Section~\ref{sec:pop-estimate}, we calculated the relative rates of per capita misconduct rate in each SCI.  That is, let $B_S$ and $W_S$ be, respectively, the average Black and White population in $SCI$ $S$ over the time period we are considering.  Let $M_{B,S}$ and $M_{W,S}$ be, respectively, the average number of Black people charged with misconducts in SCI $S$ and the average number of White people charged with misconducts in SCI $S$.  Then, the relative per capita rate by race $BW_S$ at SCI $S$ is defined to be
\begin{equation}\label{eqn:race-comp}
    BW_S = \frac{M_{B,S}/B_S}{M_{W,S}/W_S}
\end{equation}
Similar ratios are calculated for misconducts of the categories described in Section~\ref{sec:sci-comp} and the corresponding rates use the corresponding superscripts as described there.  Again, we drop the superscripts when they are clear from context.


\section{Results}\label{sec:results}

We point the reader to Appendix~\ref{sec:tables} for the data for all the SCIs and across all the categories of misconduct.  In this section, we focus on the ratios involving charges (as opposed to events and people).  
Recall, that Pennsylvania has 23 SCIS, two of which are designated as women's prisons, and the rest as men's. 
Fig~\ref{fig:map} in the Appendix visualizes the 23 SCIs on a map of Pennsylvania using SCI codes described in Table~\ref{tbl:results_summary}.

\begin{table}[htbp]
\centering
\caption{Results Summary Table}\label{tbl:results_summary}
\vspace{3mm}
\small

\begin{tabular}{l c *{8}{r}}
\toprule
& & \multicolumn{2}{c}{\textbf{\shortstack{General\\Misconduct}}} & \multicolumn{2}{c}{\textbf{\shortstack{More\\Discretionary}}} & \multicolumn{2}{c}{\textbf{\shortstack{Prehearing\\Confinement}}} & \multicolumn{2}{c}{\textbf{\shortstack{Solitary\\Confinement}}} \\
\cmidrule(lr){3-4} \cmidrule(lr){5-6} \cmidrule(lr){7-8} \cmidrule(lr){9-10}
\textbf{Full Name (Code)} & \textbf{ SL} & $RR_{S,i}$ & \textbf{$BW_S$} & \textbf{$RR_{S,i}$} & \textbf{$BW_S$} & \textbf{$RR_{S,i}$} & \textbf{$BW_S$} & \textbf{$RR_{S,i}$} & \textbf{$BW_S$} \\
\midrule
\multicolumn{10}{c}{\textbf{Men's Prisons}} \\
\hline
Laurel Highlands (LAU) & 2 & 0.889 & 1.264 & 0.912 & 1.327 & 0.678 & 1.037 & 0.879 & 1.260 \\
Mercer (MER) & 2 & 0.587 & 1.379 & 0.525 & 1.078 & 0.686 & 1.334 & 0.736 & 1.369 \\
Waymart (WAY) & 2 & 1.219 & 1.402 & 1.170 & 1.378 & 1.659 & 1.384 & 1.488 & 1.432 \\
Albion (ALB) & 3 & 1.509 & 1.421 & 1.570 & 1.392 & 1.754 & 1.638 & 1.320 & 1.288 \\
Benner Township & 3 & 0.867 & 1.467 & 0.807 & 1.372 & 1.049 & 1.502 & 0.993 & 1.447 \\
Chester (CHS) & 3 & 0.601 & 1.012 & 0.489 & 1.016 & 0.552 & 1.407 & 0.868 & 1.241 \\
Coal Township (COA) & 3 & 1.354 & 1.414 & 1.506 & 1.434 & 1.273 & 1.144 & 1.211 & 1.220 \\
Dallas (DAL) & 3 & 1.065 & 1.171 & 1.136 & 1.187 & 0.946 & 1.138 & 0.878 & 1.415 \\
Houtzdale (HOU) & 3 & 0.870 & 1.582 & 0.807 & 1.514 & 0.820 & 1.749 & 0.952 & 1.676 \\
Mahanoy (MAH) & 3 & 0.742 & 1.196 & 0.661 & 1.164 & 0.780 & 1.090 & 0.804 & 1.122 \\
Rockview (ROC) & 3 & 0.886 & 1.548 & 0.883 & 1.624 & 0.921 & 1.536 & 0.782 & 1.432 \\
Somerset (SMR) & 3 & 0.957 & 1.483 & 0.953 & 1.484 & 0.730 & 1.541 & 1.180 & 1.729 \\
Camp Hill (CAM) & 4 & 0.514 & 1.659 & 0.443 & 1.606 & 0.736 & 1.394 & 0.780 & 1.634 \\
Frackville (FRA) & 4 & 0.732 & 1.500 & 0.744 & 1.529 & 0.742 & 1.378 & 0.751 & 1.218 \\
Forest (FRS) & 4 & 1.074 & 1.557 & 1.167 & 1.675 & 0.656 & 1.269 & 0.925 & 1.588 \\
Fayette (FYT) & 4 & 0.752 & 1.323 & 0.726 & 1.446 & 1.112 & 1.224 & 0.975 & 1.336 \\
Greene (GRN) & 4 & 1.009 & 1.751 & 0.937 & 1.977 & 1.031 & 1.817 & 1.225 & 1.814 \\
Huntingdon (HUN) & 4 & 1.487 & 1.567 & 1.680 & 1.701 & 1.508 & 1.544 & 1.353 & 1.539 \\
Phoenix (PHX) & 4 & 0.992 & 1.124 & 1.018 & 1.124 & 0.879 & 0.959 & 0.842 & 1.098 \\
Pine Grove (PNG) & 4 & 1.388 & 0.958 & 1.221 & 0.979 & 1.109 & 1.138 & 1.648 & 1.064 \\
Smithfield (SMI) & 4 & 1.164 & 1.028 & 0.936 & 1.225 & 1.289 & 1.628 & 0.815 & 1.540 \\
\midrule
\multicolumn{10}{c}{\textbf{Women's Prisons}} \\
\hline
Cambridge Springs (CBS) & 2 & 1.550 & 2.266 & 1.664 & 2.192 & 1.254 & 3.974 & 1.043 & 3.585 \\
Muncy (MUN) & 4 & 1.167 & 1.657 & 1.197 & 1.760 & 1.316 & 2.240 & 1.022 & 1.721 \\
\bottomrule
\end{tabular}
\end{table}

See Table~\ref{tbl:c-ratios-men} for a summary of the variability of the rates $RR_{S,i}$ across all security levels and all male-designated SCIs.  As for an interpretation of these numbers, the fact that $RR_{\text{CAM},4}=0.514$ means that if we were to normalize all the populations of the SL-4 SCIs to be the same, for every 1 misconduct charge handed out among SL-4 SCIs (including SCI Muncy (MUN), a women's SCI), only $0.514$ are handed out at Camp Hill (CAM).  Similarly, $RR_{\text{ALB},3}=1.509$ means that, with the populations similarly normalized, for every 1 misconduct charge handed out among SL-3 SCIs, $1.509$ are handed out at SCI Albion (ALB).  The corresponding number, just for general misconduct charges, for Cambridge Springs (CBS) is $1.550$ and for Muncy (MUN) it is $1.167$.

\begin{table}
    \caption{Ranges of the ratio $RR_{S,i}$ for charges over each of the 6 classes of misconduct. In parentheses we indicate the Security Level and name of the SCI.  The minima and maxima are found among male-designated prisons.}\label{tbl:c-ratios-men}
\begin{tabular}{lcc}\hline
Misconduct type & Minimum value of $RR_{S_i}$ & Maximum value of $RR_{S_i}$ \\\hline
General misconduct & $0.514$ (CAM, SL-4) & $1.509$ (ALB, SL-3)\\
Less discretionary misconduct & $0.622$ (CAM, SL-4) & $1.461$ (PNG, SL-4)\\
Neither disc. nor non-disc.& $0.426$ (MER, SL-2) & $1.719$ (PNG, SL-4)\\
More discretionary conduct & $0.443$ (CAM, SL-4) & $1.680$ (HUN, SL-4)\\
Violent misconduct & $0.526$ (FRA, SL-4) & $1.469$ (SMI, SL-4)\\ 
Non-violent misconduct & $0.428$ (CAM, SL-4) & $1.602$ (HUN, SL-4)\\\hline
\end{tabular}
\end{table}

See Table~\ref{tbl:bw-ratios-men} for a summary of the variability of the ratios $BW_S$ across all male-designated SCIs.  As for an interpretation of these numbers, the fact that $BW_{\text{GRN}}=1.751$ means that if we were to normalize the Black and white population in SCI Greene (GRN) to be of the same size, for every 1 misconduct charge handed out to white people in GRN, $1.751$ are handed out to Black people.  The corresponding number for Cambridge Springs (CBS) is $2.266$ and for Muncy (MUN) it is $1.657$, for general misconduct charges.  We remark that across all 23 SCIs, there are 138 such ratios and fewer than $10$ are less than $1.000$.

\begin{table}
    \caption{Ranges of the ratio $BW_{S}$ for charges over each of the 6 classes of misconduct. In parentheses we indicate the Security Level and name of the SCI.  The minima and maxima are found among male-designated prisons.}\label{tbl:bw-ratios-men}
\begin{tabular}{lcc}\hline
Misconduct type & Minimum value of $BW_{S}$ & Maximum value of $BW_{S}$ \\\hline
General misconduct & $0.958$ (PNG, SL-4) & $1.751$ (GRN, SL-4)\\
Less discretionary misconduct & $0.682$ (SMI, SL-4) & $1.914$ (MER, SL-2)\\
Neither disc. nor non-disc. & $1.010$ (PNG, SL-4) & $2.133$ (HOU, SL-3)\\
More discretionary conduct & $0.979$ (PNG, SL-4) & $1.977$ (GRN, SL-4)\\
Violent misconduct & $0.993$ (PNG, SL-4) & $1.958$ (MER, SL-2)\\
Non-violent misconduct & $0.946$ (PNG, SL-4) & $1.964$ (GRN, SL-4)\\ \hline
\end{tabular}
\end{table}

See Table~\ref{tbl:harms-men} for data about the harms faced by individuals in male-designated SCIs.  The first two columns measure the number of people per 100 who end up in pre-hearing confinement.  The last two columns measure the ratio of the rates at which, normalizing things so that the Black and white population in the SCI are the same, Black and white people are assigned to pre-hearing confinement and solitary confinement.  The corresponding numbers for MUN are $13.565$ in prehearing confinement and $10.248$ in solitary confinement and for CBS are respectively, $4.310$ and $4.199$.  For example, in GRN, assuming the Black and white populations are equal, for every 1 white person sent to solitary confinement, $1.814$ Black people are sent to solitary confinement.

We draw attention to the only two women's prisons in the PADOC, SCI Muncy (MUN) and SCI Cambridge Springs (CBS) noting that, based on their lived experiences and social networks among incarcerated people, justice-impacted members of the \censor{Prison} Data Collective consider Cambridge Springs to be more punitive than Muncy, even though CBS is an SL-2 facility and MUN is an SL-4 facility. We see their experiential assessment bear out in risk ratios for pre-hearing confinement: $1.550$ for CBS, and $1.167$ for MUN. Furthemore, the Black-White disparity shows that experiences of being written-up for MUN are $2.240$ in prehearing confinement and $1.721$ in solitary confinement and for CBS respectively, $3.974$ and $3.585$. Therefore, not only is Cambridge Springs more punitive than Muncy, it is much more punitive for Black people.
\begin{table}
    \caption{Ranges of the ratio $BW_{S}$ for charges that resulted in two harms: placement in pre-hearing confinement and placement in solitary confinement. In parentheses we indicate the Security Level (SL) and name of the SCI.  The minima and maxima are found among male-designated prisons.}\label{tbl:harms-men}
\begin{tabular}{lcccc}\hline
Harm type & Min of $100\cdot M_S/P_S$ & Max of $100\cdot M_S/P_S$ & Min of $BW_{S}$ & Max of $BW_{S}$ \\\hline
Pre-hearing confinement & $2.330$ (LAU, SL-2) & $15.539$ (HUN, SL-4) & $0.959$ (PHX, SL-4) & $1.817$ (GRN, SL-4)\\
Solitary confinement & $2.962$ (MER, SL-2) & $16.529$ (PNG, SL-4) & $1.064$ (PNG, SL-4) & $1.814$ (GRN, SL-4) \\
\hline
\end{tabular}
\end{table}

\section{Discussion}

Two purported goals of the PADOC and other DOCs around the US are a uniform set of policies where people at the same security level are treated similarly and the eradication of racial biases in the system.  Technologies like STRONG-R are implemented to help achieve these goals.  The architects of STRONG-R claim that, by virtue of its dynamic nature and the carefully designed input variables, it can classify the people incarcerated by the PADOC so precisely that both 
goals would be accomplished.  

However, despite the claims and the intentions behind STRONG-R, the reality of carceral classification is filled with unevenness, racial bias and real harm.  As can be seen in Table~\ref{tbl:c-ratios-men}, there is quite a bit of variability in the rates that prison staff in each SCI write up charges when compared to other SCIs of the same security level.  For example, the fact that the highest relative rate is 3 ($3\approx 1.509/0.514$) times faster than the slowest rate suggests that misconduct charges are not being used the same way from one SCI to the next.  The fact that less discretionary misconduct charges occur twice as often at some SCIs compared to others within the same security level, despite such a misconduct requiring physical evidence, makes clear the variability of how the supposedly uniform PADOC policies are applied.

As for racial bias, the empirical evidence is clear; see Table~\ref{tbl:bw-ratios-men}.  The fact that the ratios of Black misconduct charge per capita rate to white misconduct charge rate is greater than $1.000$ more than $90\%$ of the time, greater than $1.250$ more than $60\%$ of the time, and greater than $1.500$ more than $25\%$ of the time, suggests that across the board, prison staff give misconduct charges to Black incarcerated people at a higher rate. Moreover, that these ratios can get to be as high as 2 in male-designated SCIs and 4 in female-designated SCIs (see below for more discussion of the female-designated SCIs) makes it clear that there is racial bias in how misconduct charges are handed out.  Given that misconducts are a variable that STRONG-R and similar tools take in as input, the outputs and applications of such tools are also likely to have similar bias.

As for harms, we focus on the two most obvious harms that can stem from misconduct charges, namely prehearing confinement and solitary confinement; see Table~\ref{tbl:harms-men}.  These are harms in two senses:  the elimination of certain privileges is physically harmful, and both of these outcomes have a harmful effect on a person's chances for parole.  First, we note that in some SCIs there are both more than 10 pre-hearing confinements and more than 10 solitary confinements per 100 people in a given month.  This means that in a given month it is conceivable that about $20\%$ of an SCI will have been harmed via some kind of confinement.  Not only are there a great number of people being harmed by misconduct charges, the application of these harms is biased along racial lines.  

When we look at women's prisons specifically, we can also see the arbitrariness of security level categorizations particularly clearly. Despite its security level 2 designation, SCI Cambridge Springs has the most punitive conditions of any prison (men's or women's) with respect to misconducts per capita, reflected in its RR of 1.550. SCI Cambridge Springs also has racial disparities in prehearing confinement and solitary confinement that are shockingly high compared to all other SCIs ($BW_s$ of 3.974 and 3.585 for prehearing confinement and solitary confinement, respectively, with the next highest rates being 2.240 and 1.721 at Muncy). These results confirm the observations of justice-impacted team members who have spent time at both Cambridge Springs and Muncy and have noted the stark differences in prison culture between the two women's facilities. Nevertheless, although least punitive overall among the women's facilities, Muncy's racial disparities across general misconduct, discretionary misconduct, prehearing confinement and solitary confinement are still among the highest or higher than any of the respective rates at men's prisons. 

Collectively, our findings reveal high variability in the cultures and informal practices at carceral facilities throughout the PADOC that are invisible on paper, which we argue compromises STRONG-R's ability to make objective classification decisions. Moreover, these facility-level differences are likely to contribute to feedback loops in classification decisions because the classification decision itself will alter the future variables that feed into it. Our findings also underscore the importance of including justice-impacted perspectives in the design and validation of carceral tools like STRONG-R: variation in norms and cultures at different carceral facilities are a widely understood and deeply felt reality for justice-impacted people, yet this knowledge is not reflected in the system's design or acknowledged by the tool's creators. Participatory design scholarship in the FAccT and human-computer interaction communities has embraced this understanding \cite{costanza-chock_design_2020, dillahunt_eliciting_2023, stapleton_imagining_2022, savage_how_2026}, and our work is an invitation to question and reimagine such systems' design through the lens of lived experience.

\section{Concluding thoughts and future work}

In this paper we examined bias in an input variable, misconducts, in an understudied type of carceral technology, the prison classification algorithm. We examined the prison-level variation in various aspects of misconducts, an important input varaible to STRONG-R, as well as differences in more and less discretionary misconduct charges and corresponding punishments across race. We drew attention to misconduct variability among institutions of the same security level and found rampant racial disparities in the punitive experiences of incarceration through both the frequency of being written-up (for a misconduct) as well as the harms of solitary confinement associated with it. Our work is thus a meaningful extension and connection of existing scholarship on algorithmic bias in recidivism risk assessment tools used outside the prison context.

Building on these findings, there are two future directions we would like to explore.  First, we are interested in the use of stacking charges within individual SCIs and compared to other SCIs.  Charge stacking is a practice that police use to convince accused people to take a plea deal, to convince juries that the accused before them is a greater risk than they might be, and to ensure that a District Attorney gets a conviction on at least one charge.  Their use is also racialized.  Our questions include: Does something analogous happen within the prison walls by DOCs?  If so, how does one measure that?  What are the implications?  How unevenly is it applied across the DOC? 

Second, we made the following observation about these rates and similar rates in our data:  if a punitive action happens at a high rate for white people, it happens across at a high rate for Black people, too.  How true is this phenomenon in general?  Is it true for all kinds of punitive actions or only certain ones?

\section{Endmatters}
\subsection{Ethical Considerations Statement} 

This research was conducted using data about incarcerated people collected by the Pennsylvania Department of Corrections (PADOC). Some of this data is publicly available and some was provided through a data request made to the PADOC. This data is all deidentified and is collected by the PADOC. Subsequently, our work is considered a secondary analysis of an already existing data set. This secondary analysis elides the potential harms of data collection and research on human subjects. Nevertheless, we adhere to the stipulations of our agreement and principles of research protections protocols in all of our research. In accordance with our data agreement, even though the data we were given in the data request is de-identified, we did not give access to such data to members of our team who may be represented by the data to avoid any cross-referencing of identities which may result in a breach of confidentiality. Only people conducting specific quantitative analyses had access to data from this data request. All analysis was conducted on our local machines, and no files, code, or components of data were exposed to generative models given the sensitive nature of the data.

None of this elides the larger questions of data about incarcerated people that is collected, maintained, and analyzed without their consent by prison systems. We are deeply aware of the ways in which we are embedded within larger power structures, but we have sought to develop an approach to research that is grounded in a feminist ethics of care and subsequently includes people who are in these types of data sets. Our analysis centers the questions that they believe matter and includes them as part of the research design, thus troubling some of the hierarchical power arrangements around data, analysis and expertise. As described in Section 3.2 of the Methodology, this research is part of the \censor{Prison} Data Collective, a coalition of academic researchers and justice-impacted community members that was formed in 2025. As such we have a diverse group of both academics and non-academics that share this work. We also point out that those of our members who  are justice-impacted want to see ``peer-reviewed" research on questions about the carceral experience that matter to them, to support the advocacy, counseling, and educational work they do in a world where academic expertise is valued.  Given this nature of the collective, our paper seeks to mitigate ethical concerns pertaining to our data agreement with the PADOC through representation and inclusion of the contributions of non-academic members of our collective. At the same time, we acknowledge the imperfections of our model as we work within such a data agreement and within academic norms. We face barriers in listing non-academic members of our Data Collective as co-authors in academic venues. 
We additionally continue to practice reflexivity in our writing and presentations to serve as a model for research that centers experiential knowledge and democratizes data. Even as we write this paper, we reflect on the language we use to represent the varied voices of our collective in this paper: ``us'' for the academic researchers and ``them'' for the justice-impacted members. It is indicative of the barriers we face in writing a paper for a venue that will largely be read and reviewed by researchers when we seek to center the voices of the justice-impacted.

\textbf{Generative AI Statement: We used Enterprise Google Gemini to learn examples of how to apply solutions using the python library pandas to our data set. We note that we did not use it for the data analyses themselves, which we conducted on our local and University machines to respect the data agreement with the PADOC and to not expose our data to generative models. We did not use generative AI for writing or formatting of the document.}

  \bibliographystyle{ACM-Reference-Format}
  \bibliography{misconducts}

\pagebreak
\appendix

\section{Complete data for all SCIs} \label{sec:tables}
In this appendix we present a map showing all the SCIs and all the metrics discussed above for all the SCIs in the PADOC. See Tables~\ref{tbl:baseline-men}--\ref{tbl:race-women}. 
\begin{figure}
    \centering
    \includegraphics[width=1\linewidth]{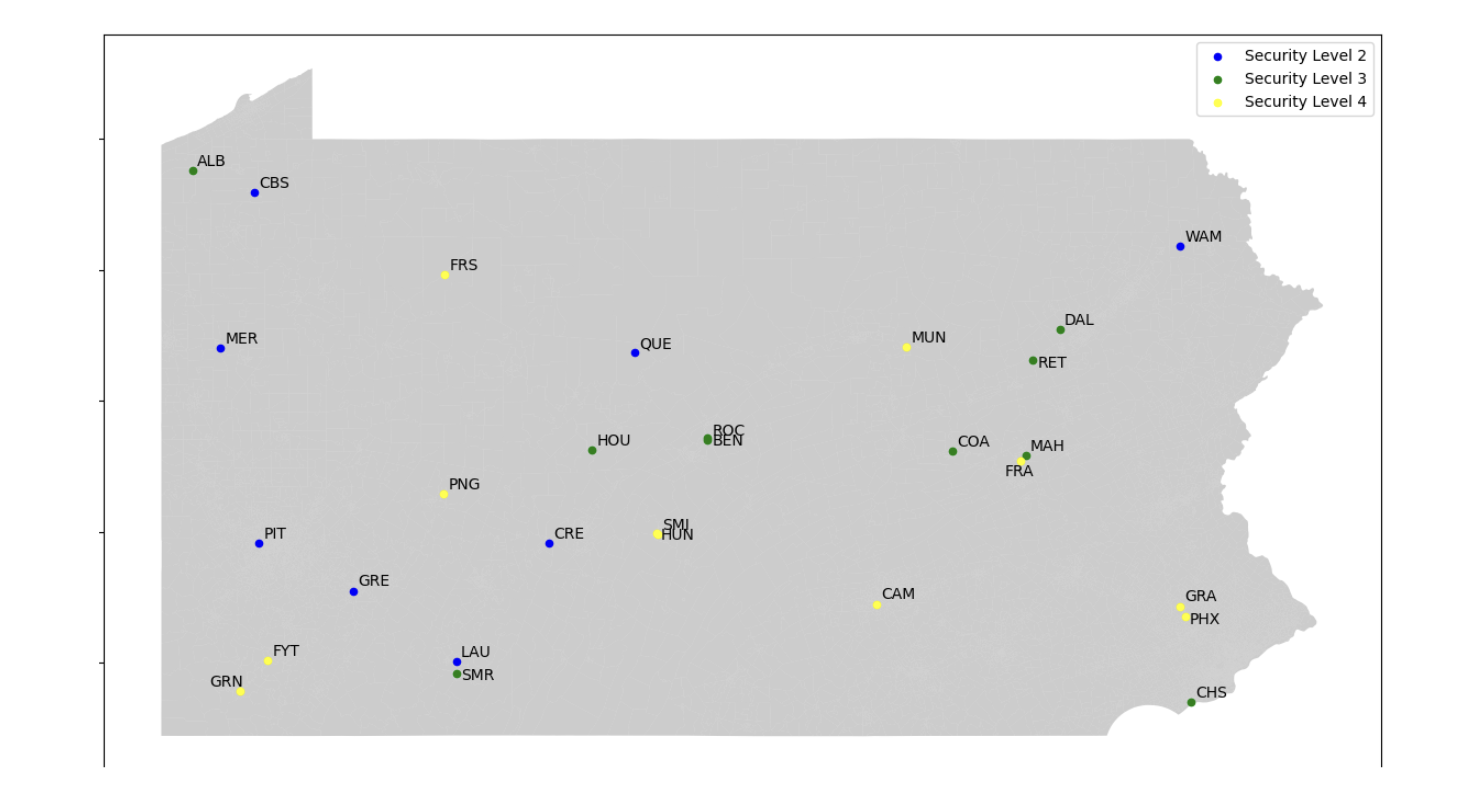}
    \caption{A map of 23 SCIs in the PADOC. Reproduced with permission from~\cite{massaro-geo}.}
    \label{fig:map}
    \Description{ A map of Pennsylvania showing the 23 SCIs across the state, color-coded by security level.}
\end{figure}

\begin{table}[htbp]
    \centering
    \caption{Misconduct Rates and Relative Rates for Men across Facilities}
    \label{tbl:baseline-men}
    
    \begin{subtable}{\textwidth}
        \centering
        \caption{General Misconduct}
        \label{subtbl:men_general}
        \footnotesize
        \setlength{\tabcolsep}{3.5pt}
\begin{tabular}{lcrrrrrrrrr}
            \toprule
            & & \multicolumn{3}{c}{Charges} & \multicolumn{3}{c}{Events} & \multicolumn{3}{c}{People} \\
            \cmidrule(r){3-5} \cmidrule(r){6-8} \cmidrule(r){9-11}
            Facility & SL & $100\cdot M_S/P_S$& $100\cdot M_i/P_i$ & $RR_{S,i}$& $100\cdot M_S/P_S$& $100\cdot M_i/P_i$ & $RR_{S,i}$& $100\cdot M_S/P_S$& $100\cdot M_i/P_i$ & $RR_{S,i}$\\
            \midrule
            LAU & 2 & 7.910 & 8.893 & 0.889 & 2.696 & 3.084 & 0.874 & 2.296 & 2.602 & 0.882 \\
            MER & 2 & 5.221 & 8.893 & 0.587 & 2.070 & 3.084 & 0.671 & 1.832 & 2.602 & 0.704 \\
            WAM & 2 & 10.840 & 8.893 & 1.219 & 3.789 & 3.084 & 1.229 & 3.322 & 2.602 & 1.276 \\
            ALB & 3 & 26.462 & 17.535 & 1.509 & 10.745 & 7.055 & 1.523 & 8.186 & 5.666 & 1.445 \\
            BEN & 3 & 15.205 & 17.535 & 0.867 & 6.509 & 7.055 & 0.923 & 5.409 & 5.666 & 0.955 \\
            CHS & 3 & 10.531 & 17.535 & 0.601 & 5.444 & 7.055 & 0.772 & 4.903 & 5.666 & 0.865 \\
\bottomrule
        \end{tabular}
    \end{subtable}
    
    \vspace{0.4cm}
    
    \begin{subtable}{\textwidth}
        \centering
        \caption{Less Discretionary Misconduct}
        \label{subtbl:men_less_disc}
        \footnotesize
        \setlength{\tabcolsep}{3.5pt}
        \begin{tabular}{lcrrrrrrrrr}
            \toprule
            & & \multicolumn{3}{c}{Charges} & \multicolumn{3}{c}{Events} & \multicolumn{3}{c}{People} \\
            \cmidrule(r){3-5} \cmidrule(r){6-8} \cmidrule(r){9-11}
            Facility & SL & $100\cdot M_S/P_S$& $100\cdot M_i/P_i$ & $RR_{S,i}$& $100\cdot M_S/P_S$& $100\cdot M_i/P_i$ & $RR_{S,i}$& $100\cdot M_S/P_S$& $100\cdot M_i/P_i$ & $RR_{S,i}$\\
            \midrule
            LAU & 2 & 1.257 & 1.505 & 0.836 & 0.929 & 1.033 & 0.899 & 0.838 & 0.957 & 0.876 \\
            MER & 2 & 1.581 & 1.505 & 1.051 & 0.961 & 1.033 & 0.930 & 0.917 & 0.957 & 0.959 \\
            WAM & 2 & 1.566 & 1.505 & 1.041 & 1.206 & 1.033 & 1.167 & 1.083 & 0.957 & 1.131 \\
            ALB & 3 & 4.704 & 3.714 & 1.266 & 2.428 & 2.317 & 1.048 & 2.221 & 2.073 & 1.071 \\
            BEN & 3 & 3.592 & 3.714 & 0.967 & 2.542 & 2.317 & 1.097 & 2.315 & 2.073 & 1.117 \\
            CHS & 3 & 3.414 & 3.714 & 0.919 & 3.005 & 2.317 & 1.297 & 2.750 & 2.073 & 1.326 \\
\bottomrule
        \end{tabular}
    \end{subtable}
\end{table}

\newcounter{tempSubtable}
\setcounter{tempSubtable}{\value{subtable}}
\clearpage

\begin{table}[htbp]
    \ContinuedFloat
    \centering
    \setcounter{subtable}{\value{tempSubtable}}
    
    \begin{subtable}{\textwidth}
        \centering
        \caption{Neither Discretionary nor Non-Discretionary }
        \label{subtbl:men_neutral}
        \footnotesize
        \setlength{\tabcolsep}{3.5pt}
        \begin{tabular}{lcrrrrrrrrr}
            \toprule
            & & \multicolumn{3}{c}{Charges} & \multicolumn{3}{c}{Events} & \multicolumn{3}{c}{People} \\
            \cmidrule(r){3-5} \cmidrule(r){6-8} \cmidrule(r){9-11}
            Facility & SL & $100\cdot M_S/P_S$& $100\cdot M_i/P_i$ & $RR_{S,i}$& $100\cdot M_S/P_S$& $100\cdot M_i/P_i$ & $RR_{S,i}$& $100\cdot M_S/P_S$& $100\cdot M_i/P_i$ & $RR_{S,i}$\\
            \midrule
            LAU & 2 & 2.113 & 2.409 & 0.877 & 1.238 & 1.437 & 0.862 & 1.076 & 1.287 & 0.836 \\
            MER & 2 & 1.026 & 2.409 & 0.426 & 0.723 & 1.437 & 0.504 & 0.673 & 1.287 & 0.523 \\
            WAM & 2 & 3.449 & 2.409 & 1.432 & 2.206 & 1.437 & 1.535 & 2.038 & 1.287 & 1.583 \\
            ALB & 3 & 5.699 & 3.590 & 1.587 & 3.434 & 2.293 & 1.498 & 3.103 & 2.105 & 1.474 \\
            BEN & 3 & 3.353 & 3.590 & 0.934 & 2.141 & 2.293 & 0.934 & 2.015 & 2.105 & 0.957 \\
            CHS & 3 & 2.110 & 3.590 & 0.588 & 1.608 & 2.293 & 0.702 & 1.574 & 2.105 & 0.748 \\
\bottomrule
        \end{tabular}
    \end{subtable}
    
    \vspace{0.4cm}
    
    \begin{subtable}{\textwidth}
        \centering
        \caption{More Discretionary Misconduct}
        \label{subtbl:men_more_disc}
        \footnotesize
        \setlength{\tabcolsep}{3.5pt}
        \begin{tabular}{lcrrrrrrrrr}
            \toprule
            & & \multicolumn{3}{c}{Charges} & \multicolumn{3}{c}{Events} & \multicolumn{3}{c}{People} \\
            \cmidrule(r){3-5} \cmidrule(r){6-8} \cmidrule(r){9-11}
            Facility & SL & $100\cdot M_S/P_S$& $100\cdot M_i/P_i$ & $RR_{S,i}$& $100\cdot M_S/P_S$& $100\cdot M_i/P_i$ & $RR_{S,i}$& $100\cdot M_S/P_S$& $100\cdot M_i/P_i$ & $RR_{S,i}$\\
            \midrule
            LAU & 2 & 4.540 & 4.979 & 0.912 & 1.936 & 2.230 & 0.868 & 1.665 & 1.903 & 0.875 \\
            MER & 2 & 2.615 & 4.979 & 0.525 & 1.247 & 2.230 & 0.559 & 1.104 & 1.903 & 0.580 \\
            WAM & 2 & 5.824 & 4.979 & 1.170 & 2.795 & 2.230 & 1.253 & 2.533 & 1.903 & 1.331 \\
            ALB & 3 & 16.059 & 10.231 & 1.570 & 8.432 & 5.072 & 1.662 & 6.626 & 4.157 & 1.594 \\
            BEN & 3 & 8.260 & 10.231 & 0.807 & 4.147 & 5.072 & 0.817 & 3.531 & 4.157 & 0.849 \\
            CHS & 3 & 5.007 & 10.231 & 0.489 & 2.707 & 5.072 & 0.534 & 2.561 & 4.157 & 0.616 \\
\bottomrule
        \end{tabular}
    \end{subtable}
\end{table}

\setcounter{tempSubtable}{\value{subtable}}
\clearpage

\begin{table}[htbp]
    \ContinuedFloat
    \centering
    \setcounter{subtable}{\value{tempSubtable}}
    
    \begin{subtable}{\textwidth}
        \centering
        \caption{Violent Misconduct}
        \label{subtbl:men_violent}
        \footnotesize
        \setlength{\tabcolsep}{3.5pt}
        \begin{tabular}{lcrrrrrrrrr}
            \toprule
            & & \multicolumn{3}{c}{Charges} & \multicolumn{3}{c}{Events} & \multicolumn{3}{c}{People} \\
            \cmidrule(r){3-5} \cmidrule(r){6-8} \cmidrule(r){9-11}
            Facility & SL & $100\cdot M_S/P_S$& $100\cdot M_i/P_i$ & $RR_{S,i}$& $100\cdot M_S/P_S$& $100\cdot M_i/P_i$ & $RR_{S,i}$& $100\cdot M_S/P_S$& $100\cdot M_i/P_i$ & $RR_{S,i}$\\
            \midrule
            LAU & 2 & 1.550 & 2.239 & 0.692 & 1.207 & 1.465 & 0.824 & 1.091 & 1.350 & 0.808 \\
            MER & 2 & 1.899 & 2.239 & 0.848 & 1.252 & 1.465 & 0.854 & 1.194 & 1.350 & 0.884 \\
            WAM & 2 & 2.993 & 2.239 & 1.337 & 2.016 & 1.465 & 1.376 & 1.864 & 1.350 & 1.381 \\
            ALB & 3 & 6.798 & 4.698 & 1.447 & 3.364 & 2.964 & 1.135 & 3.037 & 2.687 & 1.130 \\
            BEN & 3 & 4.755 & 4.698 & 1.012 & 3.338 & 2.964 & 1.126 & 3.047 & 2.687 & 1.134 \\
            CHS & 3 & 4.235 & 4.698 & 0.902 & 3.749 & 2.964 & 1.265 & 3.510 & 2.687 & 1.306 \\
\bottomrule
        \end{tabular}
    \end{subtable}
    
    \vspace{0.4cm}
    
    \begin{subtable}{\textwidth}
        \centering
        \caption{Non-violent Misconduct}
        \label{subtbl:men_non_violent}
        \footnotesize
        \setlength{\tabcolsep}{3.5pt}
        \begin{tabular}{lcrrrrrrrrr}
            \toprule
            & & \multicolumn{3}{c}{Charges} & \multicolumn{3}{c}{Events} & \multicolumn{3}{c}{People} \\
            \cmidrule(r){3-5} \cmidrule(r){6-8} \cmidrule(r){9-11}
            Facility & SL & $100\cdot M_S/P_S$& $100\cdot M_i/P_i$ & $RR_{S,i}$& $100\cdot M_S/P_S$& $100\cdot M_i/P_i$ & $RR_{S,i}$& $100\cdot M_S/P_S$& $100\cdot M_i/P_i$ & $RR_{S,i}$\\
            \midrule
            LAU & 2 & 6.360 & 6.654 & 0.956 & 2.154 & 2.451 & 0.879 & 1.838 & 2.072 & 0.887 \\
            MER & 2 & 3.322 & 6.654 & 0.499 & 1.414 & 2.451 & 0.577 & 1.242 & 2.072 & 0.599 \\
            WAM & 2 & 7.847 & 6.654 & 1.179 & 2.943 & 2.451 & 1.200 & 2.615 & 2.072 & 1.262 \\
            ALB & 3 & 19.663 & 12.837 & 1.532 & 8.924 & 5.406 & 1.651 & 6.945 & 4.400 & 1.578 \\
            BEN & 3 & 10.450 & 12.837 & 0.814 & 4.544 & 5.406 & 0.841 & 3.875 & 4.400 & 0.881 \\
            CHS & 3 & 6.296 & 12.837 & 0.490 & 2.973 & 5.406 & 0.550 & 2.793 & 4.400 & 0.635 \\
\bottomrule
        \end{tabular}
    \end{subtable}
\end{table}

\setcounter{tempSubtable}{\value{subtable}}
\clearpage

\begin{table}[htbp]
    \ContinuedFloat
    \centering
    \setcounter{subtable}{\value{tempSubtable}}
    
    \begin{subtable}{\textwidth}
        \centering
        \caption{Placement in Prehearing Confinement}
        \label{subtbl:men_prehearing}
        \footnotesize
        \setlength{\tabcolsep}{3.5pt}
        \begin{tabular}{lcrrrrrrrrr}
            \toprule
            & & \multicolumn{3}{c}{Charges} & \multicolumn{3}{c}{Events} & \multicolumn{3}{c}{People} \\
            \cmidrule(r){3-5} \cmidrule(r){6-8} \cmidrule(r){9-11}
            Facility & SL & $100\cdot M_S/P_S$& $100\cdot M_i/P_i$ & $RR_{S,i}$& $100\cdot M_S/P_S$& $100\cdot M_i/P_i$ & $RR_{S,i}$& $100\cdot M_S/P_S$& $100\cdot M_i/P_i$ & $RR_{S,i}$\\
            \midrule
            LAU & 2 & 2.330 & 3.438 & 0.678 & 0.832 & 1.140 & 0.730 & 0.807 & 1.100 & 0.733 \\
            MER & 2 & 2.358 & 3.438 & 0.686 & 0.848 & 1.140 & 0.743 & 0.812 & 1.100 & 0.738 \\
            WAM & 2 & 5.703 & 3.438 & 1.659 & 1.925 & 1.140 & 1.688 & 1.898 & 1.100 & 1.725 \\
            ALB & 3 & 12.180 & 6.943 & 1.754 & 3.946 & 2.609 & 1.513 & 3.534 & 2.447 & 1.444 \\
            BEN & 3 & 7.281 & 6.943 & 1.049 & 3.294 & 2.609 & 1.263 & 3.020 & 2.447 & 1.234 \\
            CHS & 3 & 3.834 & 6.943 & 0.552 & 1.701 & 2.609 & 0.652 & 1.693 & 2.447 & 0.692 \\
\bottomrule
        \end{tabular}
    \end{subtable}
    
    \vspace{0.4cm}
    
    \begin{subtable}{\textwidth}
        \centering
        \caption{Placement in Solitary Confinement}
        \label{subtbl:men_solitary}
        \footnotesize
        \setlength{\tabcolsep}{3.5pt}
        \begin{tabular}{lcrrrrrrrrr}
            \toprule
            & & \multicolumn{3}{c}{Charges} & \multicolumn{3}{c}{Events} & \multicolumn{3}{c}{People} \\
            \cmidrule(r){3-5} \cmidrule(r){6-8} \cmidrule(r){9-11}
            Facility & SL & $100\cdot M_S/P_S$& $100\cdot M_i/P_i$ & $RR_{S,i}$& $100\cdot M_S/P_S$& $100\cdot M_i/P_i$ & $RR_{S,i}$& $100\cdot M_S/P_S$& $100\cdot M_i/P_i$ & $RR_{S,i}$\\
            \midrule
            LAU & 2 & 3.537 & 4.025 & 0.879 & 1.646 & 1.944 & 0.847 & 1.388 & 1.666 & 0.833 \\
            MER & 2 & 2.962 & 4.025 & 0.736 & 1.539 & 1.944 & 0.792 & 1.372 & 1.666 & 0.824 \\
            WAM & 2 & 5.989 & 4.025 & 1.488 & 2.644 & 1.944 & 1.360 & 2.419 & 1.666 & 1.452 \\
            ALB & 3 & 10.458 & 7.926 & 1.320 & 6.910 & 4.761 & 1.452 & 5.355 & 3.855 & 1.389 \\
            BEN & 3 & 7.869 & 7.926 & 0.993 & 4.293 & 4.761 & 0.902 & 3.518 & 3.855 & 0.913 \\
            CHS & 3 & 6.876 & 7.926 & 0.868 & 3.962 & 4.761 & 0.832 & 3.574 & 3.855 & 0.927 \\
\bottomrule
        \end{tabular}
    \end{subtable}
\end{table}

\begin{table}[htbp]
    \centering
    \caption{Misconduct Rates and Relative Rates for Women across Facilities}
    \label{tbl:baseline-women}
    \small
    
    \begin{subtable}{\textwidth}
        \centering
        \caption{Misconduct}
        \label{subtbl:women_misconduct_gen}
        \footnotesize
        \begin{tabular}{lccrrcrrcrr}
            \toprule
            & & \multicolumn{3}{c}{Charges} & \multicolumn{3}{c}{Events} & \multicolumn{3}{c}{People} \\
            \cmidrule(r){3-5} \cmidrule(r){6-8} \cmidrule(r){9-11}
            Facility & SL & $100\cdot M_S/P_S$& $100\cdot M_i/P_i$ & $RR_{S,i}$ & $100\cdot M_S/P_S$& $100\cdot M_i/P_i$ & $RR_{S,i}$ & $100\cdot M_S/P_S$& $100\cdot M_i/P_i$ & $RR_{S,i}$ \\
            \midrule
            CBS & 2 & 13.787 & 8.893 & 1.550 & 4.444 & 3.084 & 1.441 & 3.442 & 2.602 & 1.323 \\
            MUN & 4 & 25.865 & 22.168 & 1.167 & 8.093 & 7.976 & 1.015 & 6.038 & 6.339 & 0.953 \\
            \bottomrule
        \end{tabular}
    \end{subtable}
    
    \vspace{0.6cm}
    
    \begin{subtable}{\textwidth}
        \centering
        \caption{Less Discretionary Misconduct}
        \label{subtbl:women_less_disc}
        \footnotesize
        \begin{tabular}{lccrrcrrcrr}
            \toprule
            & & \multicolumn{3}{c}{Charges} & \multicolumn{3}{c}{Events} & \multicolumn{3}{c}{People} \\
            \cmidrule(r){3-5} \cmidrule(r){6-8} \cmidrule(r){9-11}
            Facility & SL & $100\cdot M_S/P_S$& $100\cdot M_i/P_i$ & $RR_{S,i}$ & $100\cdot M_S/P_S$& $100\cdot M_i/P_i$ & $RR_{S,i}$ & $100\cdot M_S/P_S$& $100\cdot M_i/P_i$ & $RR_{S,i}$ \\
            \midrule
            CBS & 2 & 1.748 & 1.505 & 1.162 & 1.129 & 1.033 & 1.092 & 1.076 & 0.957 & 1.125 \\
            MUN & 4 & 3.967 & 4.399 & 0.902 & 2.372 & 2.635 & 0.900 & 2.010 & 2.393 & 0.840 \\
            \bottomrule
        \end{tabular}
    \end{subtable}
\end{table}

\setcounter{tempSubtable}{\value{subtable}}

\begin{table}[htbp]
    \ContinuedFloat
    \centering
    \setcounter{subtable}{\value{tempSubtable}}
    \small
    
    \begin{subtable}{\textwidth}
        \centering
        \caption{More Discretionary Misconduct}
        \label{subtbl:women_more_disc}
        \footnotesize
        \begin{tabular}{lccrrcrrcrr}
            \toprule
            & & \multicolumn{3}{c}{Charges} & \multicolumn{3}{c}{Events} & \multicolumn{3}{c}{People} \\
            \cmidrule(r){3-5} \cmidrule(r){6-8} \cmidrule(r){9-11}
            Facility & SL & $100\cdot M_S/P_S$& $100\cdot M_i/P_i$ & $RR_{S,i}$ & $100\cdot M_S/P_S$& $100\cdot M_i/P_i$ & $RR_{S,i}$ & $100\cdot M_S/P_S$& $100\cdot M_i/P_i$ & $RR_{S,i}$ \\
            \midrule
            CBS & 2 & 8.286 & 4.979 & 1.664 & 3.549 & 2.230 & 1.592 & 2.782 & 1.903 & 1.462 \\
            MUN & 4 & 14.879 & 12.434 & 1.197 & 5.740 & 5.685 & 1.010 & 4.574 & 4.632 & 0.988 \\
            \bottomrule
        \end{tabular}
    \end{subtable}
    
    \vspace{0.6cm}
    
    \begin{subtable}{\textwidth}
        \centering
        \caption{Neither Discretionary nor Non-Discretionary}
        \footnotesize
        \label{subtbl:women_neutral}
        \begin{tabular}{lccrrcrrcrr}
            \toprule
            & & \multicolumn{3}{c}{Charges} & \multicolumn{3}{c}{Events} & \multicolumn{3}{c}{People} \\
            \cmidrule(r){3-5} \cmidrule(r){6-8} \cmidrule(r){9-11}
            Facility & SL & $100\cdot M_S/P_S$& $100\cdot M_i/P_i$ & $RR_{S,i}$ & $100\cdot M_S/P_S$& $100\cdot M_i/P_i$ & $RR_{S,i}$ & $100\cdot M_S/P_S$& $100\cdot M_i/P_i$ & $RR_{S,i}$ \\
            \midrule
            CBS & 2 & 3.752 & 2.409 & 1.558 & 1.940 & 1.437 & 1.350 & 1.684 & 1.287 & 1.308 \\
            MUN & 4 & 7.020 & 5.335 & 1.316 & 3.924 & 3.141 & 1.249 & 3.238 & 2.798 & 1.157 \\
            \bottomrule
        \end{tabular}
    \end{subtable}
\end{table}

\setcounter{tempSubtable}{\value{subtable}}

\begin{table}[htbp]
    \ContinuedFloat
    \centering
    \setcounter{subtable}{\value{tempSubtable}}
    \small
    
    \begin{subtable}{\textwidth}
        \centering
        \caption{Violent Misconduct}
        \label{subtbl:women_violent}
        \footnotesize
        \begin{tabular}{lccrrcrrcrr}
            \toprule
            & & \multicolumn{3}{c}{Charges} & \multicolumn{3}{c}{Events} & \multicolumn{3}{c}{People} \\
            \cmidrule(r){3-5} \cmidrule(r){6-8} \cmidrule(r){9-11}
            Facility & SL & $100\cdot M_S/P_S$& $100\cdot M_i/P_i$ & $RR_{S,i}$ & $100\cdot M_S/P_S$& $100\cdot M_i/P_i$ & $RR_{S,i}$ & $100\cdot M_S/P_S$& $100\cdot M_i/P_i$ & $RR_{S,i}$ \\
            \midrule
            CBS & 2 & 3.015 & 2.239 & 1.347 & 1.576 & 1.465 & 1.075 & 1.417 & 1.350 & 1.049 \\
            MUN & 4 & 7.181 & 6.160 & 1.166 & 3.647 & 3.597 & 1.014 & 2.871 & 3.200 & 0.897 \\
            \bottomrule
        \end{tabular}
    \end{subtable}
    
    \vspace{0.6cm}
    
    \begin{subtable}{\textwidth}
        \centering
        \caption{Non-violent Misconduct}
        \label{subtbl:women_non_violent}
        \footnotesize
        \begin{tabular}{lccrrcrrcrr}
            \toprule
            & & \multicolumn{3}{c}{Charges} & \multicolumn{3}{c}{Events} & \multicolumn{3}{c}{People} \\
            \cmidrule(r){3-5} \cmidrule(r){6-8} \cmidrule(r){9-11}
            Facility & SL & $100\cdot M_S/P_S$& $100\cdot M_i/P_i$ & $RR_{S,i}$ & $100\cdot M_S/P_S$& $100\cdot M_i/P_i$ & $RR_{S,i}$ & $100\cdot M_S/P_S$& $100\cdot M_i/P_i$ & $RR_{S,i}$ \\
            \midrule
            CBS & 2 & 10.772 & 6.654 & 1.619 & 3.944 & 2.451 & 1.609 & 3.091 & 2.072 & 1.492 \\
            MUN & 4 & 18.684 & 16.008 & 1.167 & 6.503 & 6.260 & 1.039 & 5.199 & 5.075 & 1.024 \\
            \bottomrule
        \end{tabular}
    \end{subtable}
\end{table}

\setcounter{tempSubtable}{\value{subtable}}

\begin{table}[htbp]
    \ContinuedFloat
    \centering
    \setcounter{subtable}{\value{tempSubtable}}
    \small
    
    \begin{subtable}{\textwidth}
        \centering
        \caption{Placement in Prehearing Confinement}
        \label{subtbl:women_prehearing}
        \footnotesize
        \begin{tabular}{lccrrcrrcrr}
            \toprule
            & & \multicolumn{3}{c}{Charges} & \multicolumn{3}{c}{Events} & \multicolumn{3}{c}{People} \\
            \cmidrule(r){3-5} \cmidrule(r){6-8} \cmidrule(r){9-11}
            Facility & SL & $100\cdot M_S/P_S$& $100\cdot M_i/P_i$ & $RR_{S,i}$ & $100\cdot M_S/P_S$& $100\cdot M_i/P_i$ & $RR_{S,i}$ & $100\cdot M_S/P_S$& $100\cdot M_i/P_i$ & $RR_{S,i}$ \\
            \midrule
            CBS & 2 & 4.310 & 3.438 & 1.254 & 1.194 & 1.140 & 1.047 & 1.109 & 1.100 & 1.008 \\
            MUN & 4 & 13.565 & 10.308 & 1.316 & 3.786 & 3.327 & 1.138 & 3.407 & 3.102 & 1.098 \\
            \bottomrule
        \end{tabular}
    \end{subtable}
    
    \vspace{0.6cm}
    
    \begin{subtable}{\textwidth}
        \centering
        \caption{Placement in Solitary Confinement}
        \label{subtbl:women_solitary}
        \footnotesize
        \begin{tabular}{lccrrcrrcrr}
            \toprule
            & & \multicolumn{3}{c}{Charges} & \multicolumn{3}{c}{Events} & \multicolumn{3}{c}{People} \\
            \cmidrule(r){3-5} \cmidrule(r){6-8} \cmidrule(r){9-11}
            Facility & SL & $100\cdot M_S/P_S$& $100\cdot M_i/P_i$ & $RR_{S,i}$ & $100\cdot M_S/P_S$& $100\cdot M_i/P_i$ & $RR_{S,i}$ & $100\cdot M_S/P_S$& $100\cdot M_i/P_i$ & $RR_{S,i}$ \\
            \midrule
            CBS & 2 & 4.199 & 4.025 & 1.043 & 2.248 & 1.944 & 1.157 & 1.705 & 1.666 & 1.024 \\
            MUN & 4 & 10.248 & 10.029 & 1.022 & 5.304 & 5.568 & 0.953 & 3.900 & 4.408 & 0.885 \\
            \bottomrule
        \end{tabular}
    \end{subtable}
\end{table}

\begin{table}[htbp]
    \centering
    \caption{Misconduct Rates and Relative Rates for Men across Facilities}
    \label{tbl:race-men}
    
    \begin{subtable}{\textwidth}
        \centering
        \caption{General Misconduct}
        \label{subtbl:men_general}
        \footnotesize
        \setlength{\tabcolsep}{3.5pt}
        \begin{tabular}{lcrrrrrrrrr}
            \toprule
            & & \multicolumn{3}{c}{Charges} & \multicolumn{3}{c}{Events} & \multicolumn{3}{c}{Population} \\
            \cmidrule(r){3-5} \cmidrule(r){6-8} \cmidrule(r){9-11}
            Facility & SL & $100\cdot M_{W,S}/W_S$ & $100\cdot M_{B,S}/B_S$ & $BW_S$ & $100\cdot M_{W,S}/W_S$ & $100\cdot M_{B,S}/B_S$ & $BW_S$ & $100\cdot M_{W,S}/W_S$ & $100\cdot M_{B,S}/B_S$ & $BW_S$ \\
            \midrule
            LAU & 2 & 7.234 & 9.145 & 1.26425 & 2.445 & 3.152 & 1.289 & 2.174 & 2.532 & 1.164 \\
            MER & 2 & 4.540 & 6.263 & 1.37948 & 1.785 & 2.477 & 1.388 & 1.500 & 2.377 & 1.585 \\
            WAM & 2 & 9.428 & 13.220 & 1.40224 & 3.158 & 4.821 & 1.527 & 2.877 & 4.053 & 1.409 \\
            ALB & 3 & 22.208 & 31.555 & 1.42092 & 9.203 & 12.603 & 1.369 & 7.026 & 9.581 & 1.364 \\
            BEN & 3 & 12.407 & 18.196 & 1.46657 & 5.657 & 7.432 & 1.314 & 4.653 & 6.217 & 1.336 \\
            CHS & 3 & 10.502 & 10.630 & 1.01215 & 5.266 & 5.654 & 1.074 & 4.659 & 5.199 & 1.116 \\
\bottomrule
        \end{tabular}
    \end{subtable}
    
    \vspace{0.4cm}
    
    \begin{subtable}{\textwidth}
        \centering
        \caption{Less Discretionary Misconduct}
        \label{subtbl:men_less_disc}
        \footnotesize
        \setlength{\tabcolsep}{3.5pt}
        \begin{tabular}{lcrrrrrrrrr}
            \toprule
            & & \multicolumn{3}{c}{Charges} & \multicolumn{3}{c}{Events} & \multicolumn{3}{c}{Population} \\
            \cmidrule(r){3-5} \cmidrule(r){6-8} \cmidrule(r){9-11}
            Facility & SL & $100\cdot M_{W,S}/W_S$ & $100\cdot M_{B,S}/B_S$ & $BW_S$ & $100\cdot M_{W,S}/W_S$ & $100\cdot M_{B,S}/B_S$ & $BW_S$ & $100\cdot M_{W,S}/W_S$ & $100\cdot M_{B,S}/B_S$ & $BW_S$ \\
            \midrule
            LAU & 2 & 1.249 & 1.290 & 1.03300 & 0.864 & 1.050 & 1.214 & 0.812 & 0.894 & 1.101 \\
            MER & 2 & 1.191 & 2.280 & 1.91400 & 0.750 & 1.342 & 1.790 & 0.681 & 1.342 & 1.972 \\
            WAM & 2 & 1.317 & 1.961 & 1.48900 & 0.952 & 1.601 & 1.681 & 0.873 & 1.407 & 1.611 \\
            ALB & 3 & 4.042 & 5.474 & 1.35400 & 1.997 & 2.936 & 1.471 & 1.827 & 2.682 & 1.468 \\
            BEN & 3 & 3.245 & 3.986 & 1.22800 & 2.286 & 2.826 & 1.236 & 2.036 & 2.622 & 1.288 \\
            CHS & 3 & 3.562 & 3.270 & 0.91800 & 3.072 & 2.950 & 0.960 & 2.850 & 2.649 & 0.930 \\
\bottomrule
        \end{tabular}
    \end{subtable}
\end{table}

\setcounter{tempSubtable}{\value{subtable}}
\clearpage

\begin{table}[htbp]
    \ContinuedFloat
    \centering
    \setcounter{subtable}{\value{tempSubtable}}
    
    \begin{subtable}{\textwidth}
        \centering
        \caption{More Discretionary Misconduct}
        \label{subtbl:men_more_disc}
        \footnotesize
        \setlength{\tabcolsep}{3.5pt}
        \begin{tabular}{lcrrrrrrrrr}
            \toprule
            & & \multicolumn{3}{c}{Charges} & \multicolumn{3}{c}{Events} & \multicolumn{3}{c}{Population} \\
            \cmidrule(r){3-5} \cmidrule(r){6-8} \cmidrule(r){9-11}
            Facility & SL & $100\cdot M_{W,S}/W_S$ & $100\cdot M_{B,S}/B_S$ & $BW_S$ & $100\cdot M_{W,S}/W_S$ & $100\cdot M_{B,S}/B_S$ & $BW_S$ & $100\cdot M_{W,S}/W_S$ & $100\cdot M_{B,S}/B_S$ & $BW_S$ \\
            \midrule
            LAU & 2 & 4.064 & 5.394 & 1.327 & 1.738 & 2.292 & 1.318 & 1.572 & 1.843 & 1.172 \\
            MER & 2 & 2.528 & 2.726 & 1.078 & 1.193 & 1.301 & 1.091 & 1.023 & 1.201 & 1.174 \\
            WAM & 2 & 5.112 & 7.042 & 1.378 & 2.358 & 3.527 & 1.496 & 2.203 & 3.093 & 1.404 \\
            ALB & 3 & 13.637 & 18.986 & 1.392 & 7.127 & 10.008 & 1.404 & 5.571 & 7.898 & 1.418 \\
            BEN & 3 & 7.000 & 9.604 & 1.372 & 3.568 & 4.769 & 1.337 & 3.012 & 4.081 & 1.355 \\
            CHS & 3 & 4.990 & 5.072 & 1.016 & 2.614 & 2.817 & 1.077 & 2.406 & 2.741 & 1.139 \\
\bottomrule
        \end{tabular}
    \end{subtable}
    
    \vspace{0.4cm}
    
    \begin{subtable}{\textwidth}
        \centering
        \caption{Neutral Misconduct??}
        \label{subtbl:men_neutral}
        \footnotesize
        \setlength{\tabcolsep}{3.5pt}
        \begin{tabular}{lcrrrrrrrrr}
            \toprule
            & & \multicolumn{3}{c}{Charges} & \multicolumn{3}{c}{Events} & \multicolumn{3}{c}{Population} \\
            \cmidrule(r){3-5} \cmidrule(r){6-8} \cmidrule(r){9-11}
            Facility & SL & $100\cdot M_{W,S}/W_S$ & $100\cdot M_{B,S}/B_S$ & $BW_S$ & $100\cdot M_{W,S}/W_S$ & $100\cdot M_{B,S}/B_S$ & $BW_S$ & $100\cdot M_{W,S}/W_S$ & $100\cdot M_{B,S}/B_S$ & $BW_S$ \\
            \midrule
            LAU & 2 & 1.921 & 2.462 & 1.282 & 1.133 & 1.430 & 1.263 & 0.987 & 1.240 & 1.256 \\
            MER & 2 & 0.821 & 1.257 & 1.531 & 0.592 & 0.863 & 1.459 & 0.546 & 0.844 & 1.547 \\
            WAM & 2 & 2.998 & 4.216 & 1.406 & 1.800 & 2.881 & 1.601 & 1.721 & 2.569 & 1.492 \\
            ALB & 3 & 4.529 & 7.095 & 1.567 & 2.676 & 4.336 & 1.620 & 2.464 & 3.866 & 1.569 \\
            BEN & 3 & 2.162 & 4.606 & 2.130 & 1.427 & 2.886 & 2.022 & 1.360 & 2.693 & 1.979 \\
            CHS & 3 & 1.950 & 2.287 & 1.173 & 1.475 & 1.743 & 1.181 & 1.411 & 1.743 & 1.235 \\
\bottomrule
        \end{tabular}
    \end{subtable}
\end{table}

\setcounter{tempSubtable}{\value{subtable}}
\clearpage

\begin{table}[htbp]
    \ContinuedFloat
    \centering
    \setcounter{subtable}{\value{tempSubtable}}
    
    \begin{subtable}{\textwidth}
        \centering
        \caption{Violent Misconduct}
        \label{subtbl:men_violent}
        \footnotesize
        \setlength{\tabcolsep}{3.5pt}
        \begin{tabular}{lcrrrrrrrrr}
            \toprule
            & & \multicolumn{3}{c}{Charges} & \multicolumn{3}{c}{Events} & \multicolumn{3}{c}{Population} \\
            \cmidrule(r){3-5} \cmidrule(r){6-8} \cmidrule(r){9-11}
            Facility & SL & $100\cdot M_{W,S}/W_S$ & $100\cdot M_{B,S}/B_S$ & $BW_S$ & $100\cdot M_{W,S}/W_S$ & $100\cdot M_{B,S}/B_S$ & $BW_S$ & $100\cdot M_{W,S}/W_S$ & $100\cdot M_{B,S}/B_S$ & $BW_S$ \\
            \midrule
            LAU & 2 & 1.469 & 1.706 & 1.161 & 1.124 & 1.362 & 1.211 & 1.051 & 1.172 & 1.115 \\
            MER & 2 & 1.398 & 2.738 & 1.958 & 0.921 & 1.804 & 1.958 & 0.841 & 1.785 & 2.123 \\
            WAM & 2 & 2.638 & 3.578 & 1.356 & 1.766 & 2.419 & 1.370 & 1.625 & 2.248 & 1.383 \\
            ALB & 3 & 5.428 & 8.403 & 1.548 & 2.672 & 4.180 & 1.564 & 2.407 & 3.778 & 1.570 \\
            BEN & 3 & 3.921 & 5.658 & 1.443 & 2.747 & 3.958 & 1.441 & 2.516 & 3.596 & 1.429 \\
            CHS & 3 & 4.180 & 4.293 & 1.027 & 3.625 & 3.879 & 1.070 & 3.354 & 3.671 & 1.095 \\
\bottomrule
        \end{tabular}
    \end{subtable}
    
    \vspace{0.4cm}
    
    \begin{subtable}{\textwidth}
        \centering
        \caption{Non-violent Misconduct}
        \label{subtbl:men_non_violent}
        \footnotesize
        \setlength{\tabcolsep}{3.5pt}
        \begin{tabular}{lcrrrrrrrrr}
            \toprule
            & & \multicolumn{3}{c}{Charges} & \multicolumn{3}{c}{Events} & \multicolumn{3}{c}{Population} \\
            \cmidrule(r){3-5} \cmidrule(r){6-8} \cmidrule(r){9-11}
            Facility & SL & $100\cdot M_{W,S}/W_S$ & $100\cdot M_{B,S}/B_S$ & $BW_S$ & $100\cdot M_{W,S}/W_S$ & $100\cdot M_{B,S}/B_S$ & $BW_S$ & $100\cdot M_{W,S}/W_S$ & $100\cdot M_{B,S}/B_S$ & $BW_S$ \\
            \midrule
            LAU & 2 & 5.764 & 7.439 & 1.29100 & 1.936 & 2.548 & 1.316 & 1.737 & 2.031 & 1.169 \\
            MER & 2 & 3.142 & 3.526 & 1.12200 & 1.318 & 1.503 & 1.140 & 1.126 & 1.403 & 1.247 \\
            WAM & 2 & 6.790 & 9.642 & 1.42000 & 2.389 & 3.861 & 1.616 & 2.234 & 3.259 & 1.459 \\
            ALB & 3 & 16.780 & 23.153 & 1.38000 & 7.519 & 10.618 & 1.412 & 5.819 & 8.300 & 1.426 \\
            BEN & 3 & 8.486 & 12.538 & 1.47700 & 3.755 & 5.380 & 1.433 & 3.150 & 4.634 & 1.471 \\
            CHS & 3 & 6.322 & 6.337 & 1.00200 & 2.853 & 3.121 & 1.094 & 2.612 & 3.007 & 1.151 \\
\bottomrule
        \end{tabular}
    \end{subtable}
\end{table}

\setcounter{tempSubtable}{\value{subtable}}
\clearpage

\begin{table}[htbp]
    \ContinuedFloat
    \centering
    \setcounter{subtable}{\value{tempSubtable}}
    
    \begin{subtable}{\textwidth}
        \centering
        \caption{Placement in Prehearing Confinement}
        \label{subtbl:men_prehearing}
        \footnotesize
        \setlength{\tabcolsep}{3.5pt}
        \begin{tabular}{lcrrrrrrrrr}
            \toprule
            & & \multicolumn{3}{c}{Charges} & \multicolumn{3}{c}{Events} & \multicolumn{3}{c}{Population} \\
            \cmidrule(r){3-5} \cmidrule(r){6-8} \cmidrule(r){9-11}
            Facility & SL & $100\cdot M_{W,S}/W_S$ & $100\cdot M_{B,S}/B_S$ & $BW_S$ & $100\cdot M_{W,S}/W_S$ & $100\cdot M_{B,S}/B_S$ & $BW_S$ & $100\cdot M_{W,S}/W_S$ & $100\cdot M_{B,S}/B_S$ & $BW_S$ \\
            \midrule
            LAU & 2 & 2.311 & 2.397 & 1.037 & 0.738 & 1.001 & 1.355 & 0.728 & 0.949 & 1.303 \\
            MER & 2 & 2.087 & 2.784 & 1.334 & 0.735 & 1.036 & 1.410 & 0.689 & 1.016 & 1.474 \\
            WAM & 2 & 4.988 & 6.900 & 1.384 & 1.681 & 2.319 & 1.379 & 1.650 & 2.297 & 1.392 \\
            ALB & 3 & 9.431 & 15.450 & 1.638 & 3.064 & 4.996 & 1.630 & 2.808 & 4.399 & 1.566 \\
            BEN & 3 & 5.845 & 8.778 & 1.502 & 2.968 & 3.639 & 1.226 & 2.753 & 3.297 & 1.198 \\
            CHS & 3 & 3.234 & 4.550 & 1.407 & 1.492 & 1.928 & 1.293 & 1.476 & 1.928 & 1.307 \\
\bottomrule
        \end{tabular}
    \end{subtable}
    
    \vspace{0.4cm}
    
    \begin{subtable}{\textwidth}
        \centering
        \caption{Placement in Solitary Confinement}
        \label{subtbl:men_solitary}
        \footnotesize
        \setlength{\tabcolsep}{3.5pt}
        \begin{tabular}{lcrrrrrrrrr}
            \toprule
            & & \multicolumn{3}{c}{Charges} & \multicolumn{3}{c}{Events} & \multicolumn{3}{c}{Population} \\
            \cmidrule(r){3-5} \cmidrule(r){6-8} \cmidrule(r){9-11}
            Facility & SL & $100\cdot M_{W,S}/W_S$ & $100\cdot M_{B,S}/B_S$ & $BW_S$ & $100\cdot M_{W,S}/W_S$ & $100\cdot M_{B,S}/B_S$ & $BW_S$ & $100\cdot M_{W,S}/W_S$ & $100\cdot M_{B,S}/B_S$ & $BW_S$ \\
            \midrule
            LAU & 2 & 3.240 & 4.082 & 1.260 & 1.520 & 1.878 & 1.235 & 1.354 & 1.465 & 1.083 \\
            MER & 2 & 2.585 & 3.540 & 1.369 & 1.392 & 1.737 & 1.247 & 1.186 & 1.656 & 1.396 \\
            WAM & 2 & 5.153 & 7.381 & 1.432 & 2.295 & 3.215 & 1.401 & 2.091 & 2.951 & 1.411 \\
            ALB & 3 & 9.260 & 11.928 & 1.288 & 6.531 & 7.406 & 1.134 & 5.010 & 5.799 & 1.158 \\
            BEN & 3 & 6.437 & 9.313 & 1.447 & 3.773 & 4.839 & 1.283 & 3.078 & 3.970 & 1.290 \\
            CHS & 3 & 6.198 & 7.690 & 1.241 & 3.641 & 4.330 & 1.189 & 3.177 & 4.044 & 1.273 \\
\bottomrule
        \end{tabular}
    \end{subtable}
\end{table}

\begin{table}[htbp]
    \centering
    \caption{Misconduct Rates and Relative Rates for Women across Facilities}
    \label{tbl:race-women}
    \small
    \begin{subtable}{\textwidth}
        \centering
        \caption{General Misconduct}
        \label{subtbl:women_general}
        \footnotesize
        \setlength{\tabcolsep}{3.5pt}
        \begin{tabular}{lcrrrrrrrrr}
            \toprule
            & & \multicolumn{3}{c}{Charges} & \multicolumn{3}{c}{Events} & \multicolumn{3}{c}{Population} \\
            \cmidrule(r){3-5} \cmidrule(r){6-8} \cmidrule(r){9-11}
            Facility & SL & $100\cdot M_{W,S}/W_S$ & $100\cdot M_{B,S}/B_S$ & $BW_S$ & $100\cdot M_{W,S}/W_S$ & $100\cdot M_{B,S}/B_S$ & $BW_S$ & $100\cdot M_{W,S}/W_S$ & $100\cdot M_{B,S}/B_S$ & $BW_S$ \\
            \midrule
            CBS & 2 & 10.496 & 23.783 & 2.266 & 3.352 & 7.505 & 2.239 & 2.710 & 5.654 & 2.087 \\
            MUN & 4 & 21.297 & 35.293 & 1.657 & 6.625 & 11.130 & 1.680 & 4.889 & 8.278 & 1.693 \\
            \bottomrule
        \end{tabular}
    \end{subtable}
    
    \vspace{0.4cm}
    
    \begin{subtable}{\textwidth}
        \centering
        \caption{Less Discretionary Misconduct}
        \label{subtbl:women_less_disc}
        \footnotesize
        \setlength{\tabcolsep}{3.5pt}
        \begin{tabular}{lcrrrrrrrrr}
            \toprule
            & & \multicolumn{3}{c}{Charges} & \multicolumn{3}{c}{Events} & \multicolumn{3}{c}{Population} \\
            \cmidrule(r){3-5} \cmidrule(r){6-8} \cmidrule(r){9-11}
            Facility & SL & $100\cdot M_{W,S}/W_S$ & $100\cdot M_{B,S}/B_S$ & $BW_S$ & $100\cdot M_{W,S}/W_S$ & $100\cdot M_{B,S}/B_S$ & $BW_S$ & $100\cdot M_{W,S}/W_S$ & $100\cdot M_{B,S}/B_S$ & $BW_S$ \\
            \midrule
            CBS & 2 & 1.516 & 2.545 & 1.679 & 1.005 & 1.552 & 1.545 & 0.947 & 1.509 & 1.594 \\
            MUN & 4 & 3.593 & 4.531 & 1.261 & 2.177 & 2.657 & 1.221 & 1.757 & 2.389 & 1.360 \\
            \bottomrule
        \end{tabular}
    \end{subtable}
\end{table}

\newcounter{womenTempSubtable}
\setcounter{womenTempSubtable}{\value{subtable}}

\begin{table}[htbp]
    \ContinuedFloat
    \centering
    \setcounter{subtable}{\value{womenTempSubtable}}
    
    \begin{subtable}{\textwidth}
        \centering
        \caption{More Discretionary Misconduct}
        \label{subtbl:women_more_disc}
        \footnotesize
        \setlength{\tabcolsep}{3.5pt}
        \begin{tabular}{lcrrrrrrrrr}
            \toprule
            & & \multicolumn{3}{c}{Charges} & \multicolumn{3}{c}{Events} & \multicolumn{3}{c}{Population} \\
            \cmidrule(r){3-5} \cmidrule(r){6-8} \cmidrule(r){9-11}
            Facility & SL & $100\cdot M_{W,S}/W_S$ & $100\cdot M_{B,S}/B_S$ & $BW_S$ & $100\cdot M_{W,S}/W_S$ & $100\cdot M_{B,S}/B_S$ & $BW_S$ & $100\cdot M_{W,S}/W_S$ & $100\cdot M_{B,S}/B_S$ & $BW_S$ \\
            \midrule
            CBS & 2 & 6.342 & 13.902 & 2.192 & 2.754 & 5.697 & 2.069 & 2.243 & 4.361 & 1.945 \\
            MUN & 4 & 11.930 & 20.998 & 1.760 & 4.497 & 8.340 & 1.855 & 3.641 & 6.491 & 1.783 \\
            \bottomrule
        \end{tabular}
    \end{subtable}
    
    \vspace{0.4cm}
    
    \begin{subtable}{\textwidth}
        \centering
        \caption{Neutral Misconduct??}
        \label{subtbl:women_neutral}
        \footnotesize
        \setlength{\tabcolsep}{3.5pt}
        \begin{tabular}{lcrrrrrrrrr}
            \toprule
            & & \multicolumn{3}{c}{Charges} & \multicolumn{3}{c}{Events} & \multicolumn{3}{c}{Population} \\
            \cmidrule(r){3-5} \cmidrule(r){6-8} \cmidrule(r){9-11}
            Facility & SL & $100\cdot M_{W,S}/W_S$ & $100\cdot M_{B,S}/B_S$ & $BW_S$ & $100\cdot M_{W,S}/W_S$ & $100\cdot M_{B,S}/B_S$ & $BW_S$ & $100\cdot M_{W,S}/W_S$ & $100\cdot M_{B,S}/B_S$ & $BW_S$ \\
            \midrule
            CBS & 2 & 2.638 & 7.336 & 2.781 & 1.399 & 3.666 & 2.620 & 1.268 & 3.021 & 2.383 \\
            MUN & 4 & 5.774 & 9.764 & 1.691 & 3.232 & 5.449 & 1.686 & 2.694 & 4.385 & 1.628 \\
            \bottomrule
        \end{tabular}
    \end{subtable}
\end{table}

\setcounter{womenTempSubtable}{\value{subtable}}

\begin{table}[htbp]
    \ContinuedFloat
    \centering
    \setcounter{subtable}{\value{womenTempSubtable}}
    
    \begin{subtable}{\textwidth}
        \centering
        \caption{Violent Misconduct}
        \label{subtbl:women_violent}
        \footnotesize
        \setlength{\tabcolsep}{3.5pt}
        \begin{tabular}{lcrrrrrrrrr}
            \toprule
            & & \multicolumn{3}{c}{Charges} & \multicolumn{3}{c}{Events} & \multicolumn{3}{c}{Population} \\
            \cmidrule(r){3-5} \cmidrule(r){6-8} \cmidrule(r){9-11}
            Facility & SL & $100\cdot M_{W,S}/W_S$ & $100\cdot M_{B,S}/B_S$ & $BW_S$ & $100\cdot M_{W,S}/W_S$ & $100\cdot M_{B,S}/B_S$ & $BW_S$ & $100\cdot M_{W,S}/W_S$ & $100\cdot M_{B,S}/B_S$ & $BW_S$ \\
            \midrule
            CBS & 2 & 1.748 & 6.984 & 3.994 & 1.019 & 3.317 & 3.255 & 1.005 & 2.717 & 2.705 \\
            MUN & 4 & 6.411 & 8.759 & 1.366 & 3.348 & 4.271 & 1.276 & 2.520 & 3.532 & 1.401 \\
            \bottomrule
        \end{tabular}
    \end{subtable}
    
    \vspace{0.4cm}
    
    \begin{subtable}{\textwidth}
        \centering
        \caption{Non-violent Misconduct}
        \label{subtbl:women_non_violent}
        \footnotesize
        \setlength{\tabcolsep}{3.5pt}
        \begin{tabular}{lcrrrrrrrrr}
            \toprule
            & & \multicolumn{3}{c}{Charges} & \multicolumn{3}{c}{Events} & \multicolumn{3}{c}{Population} \\
            \cmidrule(r){3-5} \cmidrule(r){6-8} \cmidrule(r){9-11}
            Facility & SL & $100\cdot M_{W,S}/W_S$ & $100\cdot M_{B,S}/B_S$ & $BW_S$ & $100\cdot M_{W,S}/W_S$ & $100\cdot M_{B,S}/B_S$ & $BW_S$ & $100\cdot M_{W,S}/W_S$ & $100\cdot M_{B,S}/B_S$ & $BW_S$ \\
            \midrule
            CBS & 2 & 8.748 & 16.799 & 1.920 & 3.089 & 6.257 & 2.025 & 2.534 & 4.750 & 1.874 \\
            MUN & 4 & 14.887 & 26.535 & 1.782 & 5.125 & 9.376 & 1.830 & 4.179 & 7.263 & 1.738 \\
            \bottomrule
        \end{tabular}
    \end{subtable}
\end{table}

\setcounter{womenTempSubtable}{\value{subtable}}
\clearpage

\begin{table}[htbp]
    \ContinuedFloat
    \centering
    \setcounter{subtable}{\value{womenTempSubtable}}
    
    \begin{subtable}{\textwidth}
        \centering
        \caption{Placement in Prehearing Confinement}
        \label{subtbl:women_prehearing}
        \footnotesize
        \setlength{\tabcolsep}{3.5pt}
        \begin{tabular}{lcrrrrrrrrr}
            \toprule
            & & \multicolumn{3}{c}{Charges} & \multicolumn{3}{c}{Events} & \multicolumn{3}{c}{Population} \\
            \cmidrule(r){3-5} \cmidrule(r){6-8} \cmidrule(r){9-11}
            Facility & SL & $100\cdot M_{W,S}/W_S$ & $100\cdot M_{B,S}/B_S$ & $BW_S$ & $100\cdot M_{W,S}/W_S$ & $100\cdot M_{B,S}/B_S$ & $BW_S$ & $100\cdot M_{W,S}/W_S$ & $100\cdot M_{B,S}/B_S$ & $BW_S$ \\
            \midrule
            CBS & 2 & 2.510 & 9.974 & 3.974 & 0.743 & 2.590 & 3.485 & 0.729 & 2.291 & 3.143 \\
            MUN & 4 & 9.568 & 21.432 & 2.240 & 2.741 & 5.845 & 2.133 & 2.421 & 5.348 & 2.209 \\
            \bottomrule
        \end{tabular}
    \end{subtable}
    
    \vspace{0.4cm}
    
    \begin{subtable}{\textwidth}
        \centering
        \caption{Placement in Solitary Confinement}
        \label{subtbl:women_solitary}
        \footnotesize
        \setlength{\tabcolsep}{3.5pt}
        \begin{tabular}{lcrrrrrrrrr}
            \toprule
            & & \multicolumn{3}{c}{Charges} & \multicolumn{3}{c}{Events} & \multicolumn{3}{c}{Population} \\
            \cmidrule(r){3-5} \cmidrule(r){6-8} \cmidrule(r){9-11}
            Facility & SL & $100\cdot M_{W,S}/W_S$ & $100\cdot M_{B,S}/B_S$ & $BW_S$ & $100\cdot M_{W,S}/W_S$ & $100\cdot M_{B,S}/B_S$ & $BW_S$ & $100\cdot M_{W,S}/W_S$ & $100\cdot M_{B,S}/B_S$ & $BW_S$ \\
            \midrule
            CBS & 2 & 2.551 & 9.144 & 3.585 & 1.384 & 4.744 & 3.427 & 1.151 & 3.409 & 2.962 \\
            MUN & 4 & 8.266 & 14.226 & 1.721 & 4.299 & 7.342 & 1.708 & 2.989 & 5.636 & 1.886 \\
            \bottomrule
        \end{tabular}
    \end{subtable}
\end{table}

\section{Categorization of Misconduct charges into Discretionary, Non-discretionary and Neither.}
\begin{xltabular}{\textwidth}{c X}
\caption{Categorization of charges into Discretionary, Non-discretionary and Neither.}\label{tab:charges} \\
\toprule
\textbf{Reference Code} & \textbf{Charge Description} \\
\midrule
\endhead

\bottomrule
\multicolumn{2}{r}{\textit{Continued on next page}} \\
\endfoot

\bottomrule
\endlastfoot

\noalign{\vskip 2mm}
\multicolumn{2}{l}{\bfseries\large Less Discretionary} \\
\noalign{\vskip 1mm}
\hline
\noalign{\vskip 1mm}
1 & Assault \\
2 & Murder \\
3 & Rape \\
4 & Arson \\
5 & Riot \\
6 & Escape \\
7 & Robbery \\
8 & Burglary \\
9 & Kidnapping \\
10 & Unlawful restraint \\
11 & Aggravated assault \\
12 & Voluntary Manslaughter \\
13 & Extortion by threat of violence \\
14 & Involuntary deviate sexual intercourse \\
18 & Threatening, harassing, or interfering with a Department K-9 or mounted officer \\
19 & Engaging in sexual acts with others or sodomy \\
20 & Wearing a disguise or mask \\
21 & Failure to report an arrest for any violation of the Pennsylvania Crimes Code \\
22 & Possession or use of a dangerous or controlled substance \\
23 & Possession or use of intoxicating beverage \\
25 & Sexual harassment \\
27 & Tattooing \\
30 & Breaking restriction, quarantine, or informal resolution sanction \\
31 & Gambling, or conducting a gambling operation, or possession of gambling paraphernalia \\
32 & Possession or circulation of a petition, which is a document signed by inmates \\
40 & Unauthorized use of the mail, tablet, kiosk, or telephone \\
46 & Theft of services (i.e., cable TV or other facility services) \\
50 & Smoking where prohibited or possession of any tobacco products \\

\noalign{\vskip 4mm}
\hline
\noalign{\vskip 2mm}
\multicolumn{2}{l}{\bfseries\large More Discretionary} \\
\noalign{\vskip 1mm}
\hline
\noalign{\vskip 1mm}
26 & Any criminal violation of the Pennsylvania Crimes Code not setforth above \\
29 & Engaging in, or encouraging unauthorized group activity \\
33 & Using abusive, obscene, or inappropriate language to or about an employee \\
35 & Refusing to obey an order \\
36 & Possession of contraband including money, implements of escape, narcotics \\
42 & Lying to an employee \\
43 & Presence in an unauthorized area \\
52 & Any violation of a rule or regulation in the Inmate Handbook not specified above \\

\noalign{\vskip 4mm}
\hline
\noalign{\vskip 2mm}
\multicolumn{2}{l}{\bfseries\large Neither Discretionary nor Non-Discretionary} \\
\noalign{\vskip 1mm}
\hline
\noalign{\vskip 1mm}
15 & Threatening an employee or their family with bodily harm \\
16 & Fighting \\
17 & Threatening another person \\
24 & Extortion or blackmail \\
28 & Indecent exposure \\
34 & Violation of conditions of State Drug Treatment Program \\
37 & Violation of visiting regulations \\
38 & Destroying, altering, tampering with, or damaging property \\
39 & Refusing to work, attend school, attend mandatory programs, or encourage others to \\
41 & Failure to stand for count or interference with count \\
44 & Loaning or borrowing property \\
45 & Failure to report the presence of contraband \\
47 & Body punching or horseplay \\
48 & Taking unauthorized food from the dining room or kitchen \\
49 & Failure to report or unexcused absence from work, school, or mandatory program \\
51 & Possession of any item not authorized for retention or receipt by the inmate \\
53 & Kissing or inappropriate physical contact. \\
\end{xltabular}

\end{document}